\documentclass[a4paper,fleqn]{cas-sc}
\usepackage[numbers]{natbib}

\def\tsc#1{\csdef{#1}{\textsc{\lowercase{#1}}\xspace}}
\tsc{WGM} \tsc{QE} \tsc{EP} \tsc{PMS} \tsc{BEC} \tsc{DE}

\usepackage{amssymb}
\usepackage{lipsum}
\usepackage{graphicx}%
\usepackage{multirow}%
\usepackage{tabularx}
\usepackage{amsmath,amssymb,amsfonts}%
\usepackage{amsthm}%
\usepackage{mathrsfs}%
\usepackage[title]{appendix}%
\usepackage{xcolor}%
\usepackage{textcomp}%
\usepackage{manyfoot}%
\usepackage{booktabs}%
\usepackage{algorithm}%
\usepackage{algorithmicx}%
\usepackage{algpseudocode}%
\usepackage{listings}
\usepackage{appendix}
\usepackage{setspace}
\usepackage{longtable}
\usepackage{caption}
\usepackage{makecell}                  	
\usepackage{mathtools}          
\usepackage{lineno}
\newtheorem{theorem}{Theorem}[section] 
\newtheorem{remark}{Remark}[section]   
\newtheorem{proposition}{Proposition}[section] 
\begin{document}
	\let\WriteBookmarks\relax
	\def\floatpagepagefraction{1}
	\def\textpagefraction{.001}
	\shorttitle{Modeling Tumor-Immunity with Nutrition}
	\shortauthors{L Wang et~al.}
	
	\title[mode = title]{Priming anti-tumor immunity via nutritional adjuvant therapy: A mathematical modeling and virtual cohort study regarding metabolic competition}  
	
	\author[1]{Liuyu Wang}
	\author[1]{Chenghang Li}[orcid=0009-0008-4290-221X]
	\author[1]{Xiyin Liang}
	\author[1,2]{Jinzhi Lei\corref{cor1}}[orcid=0000-0002-2670-6760]
	\ead{jzlei@tiangong.edu.cn}

	\address[1]{School of Mathematical Sciences, Tiangong University, Tianjin 300387, China}
	\address[2]{Center for Applied Mathematics, Tiangong University, Tianjin 300387, China}

\cortext[cor1]{Corresponding authors}
	
\begin{abstract}
Although immunotherapy has revolutionized cancer treatment, its efficacy is frequently constrained by the metabolically hostile tumor microenvironment (TME). An important contributor is competition for shared nutrients between rapidly proliferating tumor cells and metabolically active immune effector cells. We investigated how nutritional intervention modulates this competition to favor antitumor immunity by developing and calibrating a tumor-immune model with dynamic nutritional regulation. Combining bifurcation analysis with simulations in a heterogeneous virtual mouse cohort, we compared different nutrient delivery strategies. The model predicts that nutritional regulation can generate bistability, making treatment outcomes sensitive to intervention timing and initial conditions. At the same cumulative dose, a larger initial nutrient input followed by gradual tapering produced better tumor control than constant infusion. The simulations suggest that the larger initial input accelerates T cell expansion, allowing the immune response to reduce tumor burden before nutrient delivery declines. This work provides a quantitative framework for studying nutritional modulation of tumor-immune dynamics and supports further investigation of temporally optimized nutrient delivery as an adjunct to cancer immunotherapy.
\end{abstract}
	
	
	
\maketitle
	
\section{Introduction}
\label{Sec1}
	
Cancer remains a leading cause of mortality worldwide, imposing a substantial burden on global health systems \citep{brayGlobalCancerStatistics2024, siegelCancerStatistics2024}. Despite considerable advances in cancer treatment, clinical outcomes remain profoundly influenced by the dynamic crosstalk between tumors and the host immune system \citep{hanahanHallmarksCancerNext2011, chenElementsCancerImmunity2017}. Among these advances, immunotherapies, particularly immune checkpoint inhibitors (ICIs) and adoptive cell therapies (ACTs), have become a cornerstone of modern cancer care \citep{waldmanGuideCancerImmunotherapy2020}. By restoring or augmenting antitumor immunity, these therapeutic approaches can induce durable clinical responses in patients with multiple advanced malignancies. Nevertheless, a substantial proportion of patients either fail to respond or ultimately relapse after an initial response \citep{sharmaPrimaryAdaptiveAcquired2017}. Accumulating evidence indicates that the immunosuppressive tumor microenvironment (TME), particularly the metabolic constraints it imposes on immune cell function, represents a major barrier to therapeutic efficacy \citep{binnewiesUnderstandingTumorImmune2018, reinfeldCellprogrammedNutrientPartitioning2021}.
	
Nutritional status is not merely a supportive consideration but a critical regulator of immune cell fate and function. Within the TME, nutrients provide essential substrates for cellular bioenergetic and biosynthetic processes, giving rise to intense metabolic competition between tumor cells and infiltrating immune cells \citep{xiaCancerMetabolicReprogramming2021, o2016guide,Zhang:2025aa,Foglia2026}. At the local level, tumor cells undergo extensive metabolic reprogramming, including aerobic glycolysis associated with the Warburg effect, and consume large quantities of glucose. This preferential glucose acquisition restricts T cell access to the primary metabolic substrates required for proliferation, cytokine production, and cytotoxic activity, thereby contributing to T cell dysfunction and exhaustion \citep{pmid:26321679, demartinoCancerCellMetabolism2024}. At the systemic level, adequate nutrient availability is essential for effective immune activation. Cancer-associated malnutrition and cachexia can impair immune surveillance and reduce responsiveness to immunotherapy \citep{argilesCancerCachexiaUnderstanding2014, martinez-outschoornCancerMetabolismTherapeutic2017}. Consequently, nutritional interventions are increasingly being considered not only as supportive care but also as potential adjunctive strategies for modulating immunometabolism \citep{qianCancerMetabolismDietary2021, tongDualImpactsSerine2024, murphyKetogenicDietAlters2024,Trefny:2025aa}. Although guidelines from the European Society for Clinical Nutrition and Metabolism (ESPEN) emphasize the importance of nutritional support \citep{muscaritoliESPENPracticalGuideline2021}, it remains unclear how nutrients can be delivered to sustain antitumor immunity without simultaneously promoting tumor growth. Resolving this tradeoff requires a quantitative framework that accounts for the dynamic allocation of nutrients between tumor and immune cells.
	
Mathematical modeling provides a powerful framework for resolving complex nonlinear dynamics in cancer \citep{li2025mathematical}. Ordinary differential equation (ODE) models have been widely employed to characterize coupled tumor-immune dynamics. Recent studies have examined the synergy between PD-1/PD-L1 inhibitors and IL-10 antibodies \citep{zhangMathematicalModelTumor2025a}, evaluated immunotherapy combined with FGFR-targeted therapy \citep{liMathematicalModelingTumor2024}, and investigated cellular interactions in breast cancer and personalized cancer vaccines \citep{mohammadmirzaeiInvestigatingKeyCell2022,rodriguezmessanMathematicalModelPersonalized2021}. More recent work has extended mathematical modeling to clinical prediction, tumor evolution, spatial organization, and treatment optimization. Li et al. developed a quantitative cancer-immunity cycle model that uses stochastic simulations of virtual patient cohorts to predict disease progression and survival \citep{Li.NPJSystBiolAppl.2025}. Meanwhile, Li et al. combined population dynamics with spatial agent-based modeling to characterize T cell exhaustion and evaluate immune checkpoint blockade \citep{Li.PLoSComputBiol.2026}. Chen et al. modeled negative frequency-dependent selection of neoantigens, revealing its role in antigenic heterogeneity, immune escape, and immunotherapy response \citep{Chen:2024aa}. Qi et al. integrated a reaction-diffusion model with spatial transcriptomics to identify immune patterns associated with tumor suppression and patient prognosis \citep{Qi.ProcNatlAcadSciUSA.2026}. Liu et al. combined multiscale modeling with reinforcement learning to optimize combination treatment schedules for glioblastoma \citep{Liu:2025aa}. Collectively, mathematical modeling has advanced the quantitative prediction of tumor-immune dynamics and treatment responses \citep{laiMathematicalModelingCancer2020,georgeSustainedCoevolutionStochastic2020a}. 
	
However, quantitative modeling of nutrient-mediated metabolic regulation in cancer immunotherapy remains limited. Existing models often treat nutrient availability as a fixed input or use simplified representations of the interactions among nutrients, tumor cells, and immune cells. For instance, Akman et al. \citep{akmanModelingMouseExperiments2024} examined the effects of a high-fat diet on breast cancer dynamics, but their model relied on simplifying assumptions and did not explicitly resolve rapid metabolic fluxes. Similarly, models developed by Alharbi and Rambely \citep{alharbiDynamicBehaviourStabilisation2020} and Colson et al. \citep{colsonCombiningMechanismsGrowth2022} provided theoretical insights into the effects of vitamins and other nutrients, but were limited by insufficient experimental validation or the use of discrete regulatory rules that do not represent continuous competition for metabolic resources. Consequently, few studies have quantitatively resolved the opposing effects of nutritional supplementation on tumor growth and antitumor immunity or developed time-dependent nutrient administration strategies to maximize therapeutic benefit.
	
To address this gap, we develop a data-informed mathematical model of tumor-immune dynamics that explicitly incorporates nutrient-dependent regulation, focusing on glucose as the primary rate-limiting substrate. First, we calibrate the model using experimental data from mice, thereby grounding its dynamics in observed biological responses. Next, we use bifurcation analysis to identify bistable regimes and determine how nutrient availability changes the critical threshold separating tumor persistence from clearance. We then construct a heterogeneous virtual mouse cohort to conduct \textit{in silico} trials and compare alternative nutrient infusion schedules. Across this cohort, simulations show that a time-dependent strategy with gradually decreasing doses consistently improves therapeutic outcomes by transiently strengthening the early immune response. This study establishes a quantitative framework for evaluating nutritional interventions as adjuncts to immunotherapy and highlights precision nutrient dosing as a potential strategy for balancing immune support against the risk of promoting tumor growth.
	
The paper is organized as follows. Section \ref{Sec2} presents the model formulation and analyzes its stability and bifurcation structure. Section \ref{Sec:3} reports the results of parameter estimation and sensitivity analysis, followed by virtual cohort simulations comparing alternative nutrient infusion strategies. Finally, Section \ref{Sec:4} discusses the main findings, their potential translational implications, and future directions for immunometabolic modeling.
	
\section{Mathematical model and analysis} 
\label{Sec2}
	
\subsection{Mathematical model of tumor-immune interaction}
\label{Sec:2.1}	
The dynamic interplay between tumor growth and immune surveillance is central to understanding therapeutic responses. In this context, cytotoxic T lymphocytes (CTLs) serve as key immune effectors that recognize tumor-associated antigens (TAAs) and induce apoptosis in tumor cells. Conversely, tumor cells can evade immune control through sustained proliferation and immunosuppressive remodeling of the tumor microenvironment. To capture these interactions, we formulate a baseline ordinary differential equation (ODE) model that tracks the temporal evolution of tumor burden ($C$) and the effector CTL population ($T$). This core module characterizes the reciprocal interactions between tumor cells and CTLs and identifies the conditions under which bistability emerges, thereby providing a mechanistic basis for incorporating nutrient-dependent regulation.
	
Tumor growth is modeled using logistic dynamics, which capture the constraints imposed by finite space and resources in the tumor microenvironment. CTL-mediated tumor killing is described by mass action kinetics. Accordingly, the tumor cell density $C$ satisfies
	\begin{equation}
		\label{eq:1}
		\frac{dC}{dt} = \underbrace{\alpha  \left(1-\frac{C}{C_M}\right) C}_{\text{logistic tumor growth}} - \underbrace{\eta T C}_{\text{CTL mediated tumor killing}}.
	\end{equation}
Here, $\alpha$ is the intrinsic tumor growth rate, $C_M$ is the tumor carrying capacity, and $\eta$ is the CTL-mediated tumor killing rate.
	
The effector CTL population increases through both the differentiation of na\"{i}ve CD8+ T cells and the proliferation of activated CTLs. Tumor-associated antigens are processed and presented by antigen-presenting cells, promoting the differentiation of the available na\"{i}ve CD8+ T cell pool ($T_0$) into effector CTLs. Continued antigenic stimulation also promotes the clonal expansion of activated CTLs. Accordingly, the CTL population dynamics are described by
	\begin{equation}
		\label{eq:2}
		\frac{dT}{dt} = \underbrace{\left(\lambda T+\lambda_{TT_0}T_0\right)g(C)}_{\text{CTL proliferation and differentiation}} - \underbrace{d_TT}_{\text{death}}.
	\end{equation}
	Here, $\lambda$ is the proliferation rate of activated CTLs, $\lambda_{TT_0}$ is the differentiation rate of na\"{i}ve CD8+ T cells, $T_0$ is the available na\"{i}ve T cell pool, and $d_T$ is the natural death rate of effector CTLs. Since both CTL proliferation and differentiation are driven by tumor-dependent antigenic stimulation, their dependence on the tumor cell density $C$ is captured by the activation function
	\begin{equation}
		g(C) = \rho+(1-\rho)\frac{C^2}{K_C^2+C^2}.
	\end{equation}
	This Hill function increases monotonically with tumor burden. The parameter $\rho\in[0,1)$ represents the basal activation level in the absence of tumor antigens, while $K_C$ is the tumor burden required for half-maximal activation. The Hill coefficient of $2$ reflects cooperative immune activation.
	
\subsection{Nondimensionalization and dynamical analysis}
\label{Sec:2.2}
	
	To simplify the mathematical analysis and identify the key parameter combinations governing system dynamics, we rescale the tumor and CTL populations. The tumor population $C$ is normalized by its carrying capacity $C_M$. For the CTL population $T$, we define the reference scale $T_{\mathrm{ref}}=\frac{\lambda_{TT_0}T_0}{d_T}$. This scale represents the CTL level determined by the balance between na\"{i}ve T cell differentiation and effector CTL death under full immune activation and in the absence of CTL proliferation. The rescaled variables are defined as
	$$
	x = \frac{C}{C_M},\qquad y=\frac{T}{T_{\mathrm{ref}}} = \frac{d_TT}{\lambda_{TT_0}T_0}.
	$$
	
	Substituting these variables into Eqs. \eqref{eq:1} and \eqref{eq:2} yields the rescaled system
	\begin{equation}
		\label{system1}
		\left\{
		\begin{aligned}
			\frac{dx}{dt} &= \alpha x(1-x)-\beta xy, \\
			\frac{dy}{dt} &= d_T\left((\mu y+1)g(x)-y\right),
		\end{aligned}
		\right.
	\end{equation}
	where the activation function becomes $ g(x)=\rho+(1-\rho)\frac{x^2}{a^2+x^2}$. The composite parameters are defined as:
	$$
	\beta=\frac{\lambda_{TT_0}}{d_T}\eta T_0,\qquad a=\frac{K_C}{C_M},\qquad \mu=\frac{\lambda}{d_T}. 
	$$
Here, $\beta$ represents the effective CTL killing strength at the reference CTL level, $a$ is the normalized tumor burden required for half-maximal immune activation, and $\mu$ is the ratio of CTL proliferation to death. We assume $0<\mu<1$, ensuring that CTL death exceeds the maximal proliferation rate and prevents unbounded CTL expansion even under maximal antigenic stimulation.
	
Before investigating the specific bifurcation structures, we establish the mathematical well-posedness of the model and rule out oscillatory behavior. This ensures that the system dynamics are biologically realistic and phenomenologically consistent.
	
Here, we present the key results. Detailed proofs are provided in Appendix~\ref{app:2dproofs}.
	
\begin{proposition}[\textbf{Positivity and Boundedness}]
\label{prop:invariant_set}
Assume the initial conditions satisfy $x(0) > 0$ and $y(0)  > 0$. The system \eqref{system1} admits a unique solution defined for all $t \ge 0$, and the feasible region
\begin{equation}
\Omega = \left\{(x, y) \in \mathbb{R}^2_+ \ \bigg|\ 0 < x \le 1, \ 0 < y \le \frac{1}{1 - \mu} \right\} 
\end{equation}
is a positively invariant set and a global attractor for all positive trajectories.
\end{proposition}
	
Next, we investigate the possibility of periodic solutions, which often correspond to autoimmune cycles or infinite oscillations in clinical settings.
	
\begin{theorem}[\textbf{Non-existence of Periodic Orbits}]
\label{thm:dulac}
The system \eqref{system1} admits no periodic orbits, homoclinic loops, or heteroclinic cycles within the simply connected region $\mathbb{R}^2_+$.
\end{theorem}
	
\begin{remark}[\textbf{Global Stability Implication}]
Since solutions are bounded within the compact set $\Omega$ (Proposition \ref{prop:invariant_set}) and no periodic orbits exist (Theorem~\ref{thm:dulac}), the Poinca\'{e}-Bendixon theorem implies that every trajectory of system \eqref{system1} must converge to an equilibrium point. This simplifies the global dynamics analysis to determining the stability of fixed points based on parameter configurations.
\end{remark}
	
The long-term behavior of the system converges to its fixed points (equilibria). We now analyze the existence and stability of these points to understand the conditions under which the tumor is either eradicated or establishes a persistent burden. Equilibria $E = (x^*, y^*)$ are solutions to the algebraic system
\begin{equation}
\label{eq:equilibria}
\left\{
\begin{aligned}
x (\alpha (1 - x) - \beta y) &= 0, \\
d_T ((\mu y + 1) g(x) - y) & = 0.
\end{aligned}\right.
\end{equation}
	
This system always admits a tumor-free equilibrium, denoted by $E_0$. Setting $x^* = 0$, the second equation yields $y^* = \frac{\rho}{1 - \mu\rho}$. Thus, $E_0 = \left(0, \frac{\rho}{1 - \mu \rho}\right)$. This state represents a scenario in which the tumor is completely cleared, and the immune system returns to a basal surveillance state.
	
A second type of equilibrium, the tumor-present equilibrium, exists when $x^* > 0$. From the first equation of \eqref{eq:equilibria}, the nullcline for the tumor population is $y = \frac{\alpha}{\beta} (1-x)$. Substituting this relation into the second equation yields a scalar equation for $x^*$:
\begin{equation}
\label{eq:g_equals_f}
g(x^*) = \underbrace{\frac{\alpha (1 - x^*)}{\mu\alpha(1 - x^*) + \beta}}_{f(x^*)}.
\end{equation} 
The existence of a solution $x^* \in (0, 1)$ depends on the intersection of the monotonically increasing function $g(x)$ (immune activation) and the monotonically decreasing function $f(x)$ (immune steady-state). A unique positive solution exists if and only if $g(0) < f(0)$ and $g(1) > f(1)$. Since $f(1) = 0$ and $g(1) > 0$, the condition simplifies to $g(0) < f(0)$, i.e., $\rho < \frac{\alpha}{\mu \alpha + \beta}$, or equivalently, 
\begin{equation}
\alpha > \frac{\beta\rho}{1 - \mu \rho}.
\end{equation}
	
This inequality reveals a critical threshold. We define the immune control number ($R_I$) as the ratio of the tumor's intrinsic growth rate to the critical immune suppression rate:
\begin{equation}
R_I = \frac{\alpha}{\alpha_c}\quad \text{where} \quad \alpha_c = \frac{\beta\rho}{1 - \mu \rho}.
\end{equation}
The parameter $\alpha_c$ represents the threshold of tumor aggressiveness above which the basal immune response is insufficient to control the tumor. The system's global dynamics can now be summarized.
	
\begin{theorem}[\textbf{Global Dynamics via Transcritical Bifurcation}]
\label{thm:main_dynamics}
For system \eqref{system1} with biologically realistic parameters ($\mu < 1$, $\rho< 1$), the global dynamics are determined by the Immune Control Number $R_I$:
\begin{enumerate}
\item \textbf{Tumor clearance ($R_I < 1$):} The tumor-free equilibrium $E_0$ is the unique, globally asymptotically stable equilibrium in the invariant set $\Omega$. The tumor-present equilibrium $E_1$ does not exist in the positive quadrant.
\item \textbf{Tumor persistence ($R_I > 1$):} The tumor-free equilibrium $E_0$ becomes an unstable saddle point. A unique tumor-present equilibrium $E_1 = (x^*, y^*)$ emerges and is globally asymptotically stable for all initial conditions in the interior of $\Omega$.
\item \textbf{Bifurcation Point ($R_I = 1$):} The system undergoes a transcritical bifurcation at $\alpha = \alpha_c$, where the two equilibria collide at $E_0$ and exchange stability.
\end{enumerate}
\end{theorem}
	
\subsection{Mathematical model of tumor-immune-metabolic interaction}
\label{Sec:2.3}
	
To quantitatively capture the metabolic "tug-of-war" within the TME, we extend the baseline 2D framework by introducing a continuously varying nutrient concentration, $R(t)$. In this study, $R(t)$ denotes the local effective glucose concentration, and glucose serves as the representative rate-limiting, metabolically available substrate in the tumor microenvironment. Systemic macronutrient intake influences $R(t)$ indirectly through digestion, absorption, vascular transport, tissue perfusion, and local clearance \citep{Zhang2024Nano}. In our modeling framework, nutrient availability modulates the tumor-immune ecosystem through three core metabolism-dependent processes: (i) fueling the rapid biosynthesis and proliferation of tumor cells \citep{Pavlova2016,VanderHeiden2009}; (ii) supporting the ATP-demanding clonal expansion and differentiation of T cells \citep{buckCellMetabolismDrives2015}; and (iii) sustaining the cytotoxic machinery of effector T cells \citep{Zhang2022,pmid:26321679}.
	
Because the activation and effector functions of T cells, as well as the unconstrained mitosis of tumor cells, rely heavily on external nutrient availability, we modify these three key kinetic parameters by treating them as dynamic variables regulated by $R(t)$: the maximal tumor proliferation rate $\alpha(R)$, the T cell self-proliferation rate $\lambda(R)$, and the immune killing efficiency $\eta(R)$. To capture these saturable, dose-dependent dependencies, we model them using Hill-type functions:
\begin{eqnarray}
\alpha(R) &=& \alpha_0\left(1 + \alpha_R \dfrac{R^{n_1}}{K_R^{n_1} + R^{n_1}}\right),\\
\eta(R) &=&\eta_0 \left(1+ \eta_R\dfrac{R^{n_2}}{{K_R}^{n_2}+R^{n_2}}\right), \\
\lambda(R) &=&\lambda_0 \left(1+\lambda_R \dfrac{R^{n_3}}{{K_R}^{n_3}+R^{n_3}}\right).
\end{eqnarray}
Here, $\alpha_0$, $\lambda_0$, and $\eta_0$ denote the basal rates under nutrient-depleted conditions. The parameters $\alpha_R$, $\lambda_R$, and $\eta_R$ represent the maximal fold-enhancements driven by nutrient abundance, quantifying the sensitivity of each cellular process to nutritional support; $K_R$ is the half-saturation constant, and the Hill coefficients $n_1$, $n_2$, $n_3$ govern the steepness of the metabolic response.
	
Simultaneously, we introduce a governing equation for $R(t)$ based on mass balance. For the analytical model in this section, we assume a constant effective exogenous nutrient supply rate $R_0$, which represents the net substrate influx entering the local tumor microenvironment. The nutrient pool is competitively cleared by tumor cells, T cells, and natural turnover, with rate constants $\gamma_C$, $\gamma_T$, and $\gamma_R$, respectively. Incorporating these mechanisms yields the augmented 3D tumor-immune-nutrient dynamical system:
\begin{equation}
\label{eq:9}
\left\{
\begin{aligned}
\dfrac{dC}{dt} &= {\alpha(R) C \left(1 - \dfrac{C}{C_M}\right)}-\eta(R)TC,\\ 
\dfrac{dT}{dt} &=  {(\lambda(R) T + \lambda_{T T_0} T_0)\left(\rho + (1 - \rho) \dfrac{C^2}{{K_C}^2 + C^2}\right)}-d_T T, \\ 
\dfrac{dR}{dt} &= R_0-\gamma_C C R-\gamma_T T R-\gamma_R R.
\end{aligned}
\right.
\end{equation}
	
\begin{remark}[\textbf{Metabolic Immunosuppression and the Warburg Effect}]
Owing to the Warburg effect and oncogenic metabolic reprogramming, tumor cells typically consume nutrients at a substantially faster rate than infiltrating immune cells. Accordingly, we adopt the parameter condition $\gamma_C > \gamma_T$ (specifically, $\gamma_C \approx 10\times \gamma_T$ in our numerical simulations). This asymmetric metabolic capacity creates a double-edged sword for nutritional therapy: na\"{i}ve supplementation via increased $R_0$ may inadvertently accelerate tumor expansion if the tumor's nutrient clearance outpaces the concurrent enhancement of antitumor immunity.
\end{remark}
	
\subsubsection{Nondimensionalization and well-posedness} 
\label{sec:2.3.1}
	
Before investigating the steady-states and bifurcation structures of the 3D system, we rewrite Eq. \eqref{eq:9} as a dimensionless form. This mathematical procedure reduces the number of free parameters and aggregates them into key mechanistic groups. 
	
Consistent with the scaling in Section \ref{Sec:2.2}, we introduce the dimensionless nutrient concentration $z = \frac{R}{K_R}$. We define the dimensionless therapeutic infusion rate $\sigma = \frac{R_0}{K_R}$, and the scaled consumption rates $\gamma_{C1} = \gamma_C C_M$, $\gamma_{T1} = \gamma_T \frac{\lambda_{T T_0} T_0}{d_T}$. The non-dimensional 3D dynamical system is thus derived as
	\begin{equation}
		\label{eq:nondim_3D}
		\left\{\begin{aligned}
			\dfrac{dx}{dt} &= \alpha(z) x(1 - x) - \beta(z) x y, \\
			\dfrac{dy}{dt} &= d_T ((\mu(z) y+1) g(x) - y),\\
			\dfrac{dz}{dt}&= \sigma-\gamma_{C1} x z-\gamma_{T1}y z-\gamma_{R} z,
		\end{aligned}
		\right.
	\end{equation}
	where the normalized immune activation function remains $g(x) = \rho + (1-\rho) \dfrac{x^2}{a^2 + x^2}$, and the functional parameters are now $z$-dependent:
	\begin{equation}
		\begin{aligned}
			\alpha(z)&=\alpha_0 \left(1+\alpha_R \dfrac{z^{n_1}}{1+z^{n_1}}\right),\\
			\beta(z) &= \beta_0 \left(1+\eta_R \dfrac{z^{n_2}}{1+z^{n_2}}\right), \quad \text{with}\ \beta_0 = \dfrac{\lambda_{T T_0} T_0 \eta_0}{d_T},\\
			\mu(z) &= \mu_0 \left({1+\lambda_R \dfrac{z^{n_3}}{1+z^{n_3}}}\right), \quad \text{with}\ \mu_0 = \dfrac{\lambda_0}{d_T}.
		\end{aligned}
	\end{equation}
	
To ensure that system \eqref{eq:nondim_3D} is mathematically well-posed and biologically and physically meaningful, we first establish the positivity and boundedness of its solutions.
	
Here, we present the key results. Detailed proofs are provided in  Appendix~\ref{app:3dproofs}.
	
\begin{theorem}[\textbf{Positivity and Boundedness}]
		\label{th:wellposeness_3D}
		Assume that the initial conditions satisfy $(x(0), y(0), z(0)) \in \mathbb{R}^3_+$ and  $\mu_{\mathrm{max}} = \mu_0 (1 + \lambda_R) < 1$. Then, the solutions $(x(t), y(t), z(t))$ of system \eqref{eq:nondim_3D} are strictly positive for all $t > 0$. Furthermore, the set
		\begin{equation}
			\Psi = \left\{ (x, y, z) \in \mathbb{R}^3_+ \ \middle| \ 0 \leq x \leq 1, \ 0 \leq y \leq Y_{\mathrm{max}}, \ 0 \leq z \leq Z_{\mathrm{max}} \right\},
		\end{equation}
		is a positively invariant trapping region for the system, where $Y_{\mathrm{max}} = \frac{1}{1 - \mu_{\mathrm{max}}}$ and $Z_{\mathrm{max}} = \frac{\sigma}{\gamma_R}$. 
	\end{theorem}

\begin{remark}[\textbf{Biological Interpretation of $\mu_{\max}<1$}]
The assumption $\mu_{\max}<1$ is a sufficient condition for the uniform boundedness of the T cell population in system \eqref{eq:nondim_3D}. In particular, it ensures that, under maximal modeled self-renewal, the effective T cell loss term dominates for large $y$. Biologically, this corresponds to a conservative homeostatic regime in which nutrient-enhanced T cell expansion is ultimately limited by exhaustion and apoptosis. This assumption is introduced to support the analytical boundedness result.
\end{remark}
	
\subsubsection{Equilibria and local stability analysis}
\label{sec:2.3.2}
The steady states $E = (x^*, y^*, z^*)$ of system \eqref{eq:nondim_3D} dictate the long-term clinical outcomes (e.g., tumor eradication vs. persistent disease) under a constant nutritional intervention $\sigma$. Setting the vector field to zero yields the algebraic system:
	\begin{equation}
		\label{eq:steady_state}
		\left\{
		\begin{aligned}
			x \big(\alpha(z) (1 - x) - \beta(z)  y\big) &= 0, \\
			d_T \big((\mu(z) y + 1) g(x) - y\big) &= 0, \\
			\sigma - z \big( \gamma_{C1} x  + \gamma_{T1} y + \gamma_{R}\big) &= 0.
		\end{aligned}\right.
	\end{equation}
	
\textbf{Existence of Equilibrium Points.} To determine the existence of solutions, we decouple the 3D root-finding problem into a 1D scalar function defined by the nutrient concentration $z^*$. Let us define the nutrient-dependent tumor-to-immune fitness ratio as $\nu(z) = \frac{\alpha(z)}{\beta(z)}$.
	
\begin{theorem}[\textbf{Existence of Steady States}]
\label{th:existence}
Consider system \eqref{eq:nondim_3D} with strictly positive parameters and $\mu_{\mathrm{max}} < 1$. 
\begin{enumerate}
\item[(i)] \textbf{Tumor-free equilibrium:} There always exists a unique tumor-free equilibrium $E_0 = \left(0, \frac{\rho}{1 - \mu(z^*)\rho}, z^*\right)$, where $z^* \in \left(0, \frac{\sigma}{\gamma_R} \right)$ is uniquely determined by the exogenous infusion $\sigma$.
\item[(ii)] \textbf{Tumor-present equilibrium:} Define the functional mapping $h: \mathbb{R}_+ \to \mathbb{R}$ and $f: \mathbb{R}_+^2 \to \mathbb{R}$ as
$$
h(z) = \frac{\sigma/z - \gamma_{T1} \nu(z) - \gamma_{R}}{\gamma_{C1} - \gamma_{T1} \nu(z)},\quad f(x, z) = \frac{\nu(z) (1 - x)}{\mu(z) \nu(z) (1 - x) + 1}.
$$
An endemic tumor-present equilibrium $E_1 = (x^*, y^*, z^*)$ exists in the interior of $\Psi$ if and only if there exists a root $z^* > 0$ satisfying the geometric intersection condition
$$
g \big(h(z^*)\big) = f\big(h(z^*), z^*\big),
$$subject to $0 < h(z^*) < 1$. In this scenario, $E_1$ takes the form $E_1 = \left(h(z^*), \nu(z^*)(1 - h(z^*)), z^*\right)$.
\end{enumerate}
\end{theorem}
	
\textbf{Local Stability Analysis.}
The precise parameter conditions dictating whether the tumor persists or goes extinct are determined by the local asymptotic stability of these steady states, formalized via the Jacobian matrices. 
	
\begin{theorem}[\textbf{Stability and the Nutritional Control Threshold}]
\label{th:stability}
For the biologically feasible region $\Psi$, the stability properties of the equilibria are governed as follows:
\begin{enumerate}
\item[(i)] The tumor-free equilibrium $E_0$ is locally asymptotically stable if and only if the \textbf{Nutrient-Dependent Immune Control Number}, defined as $\mathcal{R}_I(z^*)$, strictly satisfies:
\begin{equation}
\label{eq:RI_z}
\mathcal{R}_I(z^*) = \frac{\alpha(z^*) \big( 1 - \mu(z^*)\rho \big)}{\beta(z^*) \rho} < 1.
\end{equation}
\item[(ii)] For the tumor-present equilibrium $E_1$, let its characteristic polynomial be $\lambda^3 + a_1 \lambda^2 + a_2\lambda  + a_3 = 0$. By the Routh-Hurwitz criterion, $E_1$ is asymptotically stable if and only if $a_1 > 0$, $a_3 > 0$, and $a_1 a_2 - a_3 > 0$.
\end{enumerate}
\end{theorem}
	
\begin{remark}[\textbf{Dynamical Consequences of the Routh-Hurwitz Conditions}]
Unlike the baseline parameterization, the highly non-linear nature of the Hill-type functional forms $\alpha(z), \beta(z)$, and $\mu(z)$ allows for topological variations in the $E_1$ sub-manifold. Specifically, fluctuations in nutritional inflow ($\sigma$) can cause a violation of the condition $a_1 a_2 - a_3 > 0$, leading to a Hopf bifurcation, or $a_3 = 0$ resulting in a saddle-node bifurcation. This mathematical complexity precisely underlines the \textit{bistability and hysteresis phenomena} explored numerically in Section \ref{Sec:3}.
\end{remark}
	
\subsection{Parameter estimation and biological plausibility}
\label{Sec:2.4}
To ensure that numerical simulations reflect physiological realities, we systematically calibrate the baseline and nutrition-related parameters using published experimental data and established biological paradigms. A comprehensive summary of all parameter values is provided in Table~\ref{tab:pars}.
	
	\begin{table}[ht]
		\centering
		\renewcommand\arraystretch{1}
		\caption{Summary of parameter values.}
		\label{tab:pars}
		\begin{tabular}{clllc}
			\toprule
			Parameter & Biological meaning & Value & Unit & Source \\
			\midrule
			$\alpha_0$ & Maximum proliferation rate of tumor cells & $0.18$ & $\text{day}^{-1}$ & \multirow{6}{*}{Data fitting}\\
			$C_M$ & Carrying capacity of tumor cells & $8.74\times 10^8$ & cells & \\
			$\eta_{0}$ & Killing rate of T cells & $1.41 \times 10^{-10}$ & $\text{cell}^{-1}\text{day}^{-1}$ &  \\
			$\lambda_{0}$ & Maximum proliferation rate of T cells & $0.08$ & $\text{day}^{-1}$ &  \\
			$\lambda_{T T_0}$ & Maximum differentiation rate of $T_0$ & $0.04$ & $\text{day}^{-1}$ &  \\
			$\rho$ & Baseline activity level of T cells & $0.76$& - &	\\
			\hline
			$T_0$ & na\"{i}ve T cells & $9.39\times 10^8$ & cells &\multirow{3}{*}{\citep{liMathematicalModelingTumor2024}} \\
			$d_T$ & Apoptosis rate of T cells & $0.18$& $\text{day}^{-1}$ &	\\
			$K_C$ & Half-saturation constant of tumor cells & $1 \times 10^7$ & cells & 	\\
			\hline
			$\alpha_R$ & Tumor proliferation nutrient factor & $8$ & - & Estimated \\
			$\eta_R$ & T cell killing nutrient factor & $8$ & - & Estimated \\
			$\lambda_R$ & T cell proliferation nutrient factor & $10$ & - & Estimated \\
			$K_R$ & Half-saturation constant of nutrient & $1$ & - & Estimated \\
			$n_1$, $n_2$, $n_3$ & Hill coefficient & $2$, $2$, $4$ & - & Estimated \\
			$\gamma_C$ & Nutrient consumption rate of tumor cells & $7.3 \times 10^{-9}$ & $\text{cell}^{-1}\text{day}^{-1}$ & Estimated \\
			$\gamma_T$ & Nutrient consumption rate of T cells & $7.3 \times 10^{-10}$ & $\text{cell}^{-1}\text{day}^{-1}$ & Estimated \\
			$\gamma_R$ & Natural clearance rate of nutrients & $1.6 $& $\text{day}^{-1}$ & Estimated \\
			\bottomrule
		\end{tabular}
	\end{table}
	
\subsubsection{Nutrient clearance and half-saturation}
\label{sec:2.4.1}
	
Basal nutrient turnover in the microenvironment defines the baseline nutrient dynamics. Without loss of generality, we scale the effective nutrient concentration by adopting a common reference half-saturation constant, $K_R  = 1$. The same value of $K_R$ is assigned to nutrient-dependent tumor proliferation, T cell proliferation, and CTL-mediated cytotoxicity because the available longitudinal tumor data do not permit reliable independent calibration of three distinct saturation constants. Disparities in the uptake of the shared substrate are instead captured by the asymmetric consumption rates $\gamma_C > \gamma_T$, while divergence in downstream cellular responses is accounted for by the maximal fold-enhancements $(\alpha_R,\lambda_R,\eta_R)$ and Hill coefficients $(n_1,n_2,n_3)$. This simplification avoids unnecessary over-parameterization and keeps the subsequent sensitivity and bifurcation analyses mathematically tractable.
	
This simplification is also biologically plausible. Because $R(t)$ represents the extracellular glucose pool, both tumor cells and activated effector T cells rely on the same primary transport systems, predominantly utilizing GLUT1 (SLC2A1), for which the reported Michaelis constants typically fall within the same millimolar range \citep{suades2023establishing, muecklerSLC2GLUTFamily2013}. These observations support the use of a shared $K_R$ as a justifiable first-order phenomenological approximation. Cell-specific affinities can be incorporated when higher-resolution empirical measurements become accessible.
	
The background clearance of the local nutrient pool is modeled as a linear-order decay, $dR/dt =-\gamma_RR$. Because direct kinetic measurements of interstitial glucose turnover $R(t)$ are unavailable, we assume that $20\%$ of an acute glucose input remains after 24 hours, consistent with the rapid substrate consumption observed in proliferating tissues \citep{VanderHeiden2009, Pavlova2016}. This yields $\gamma_R = -\ln(0.2)\, \mathrm{day}^{-1} \approx 1.61\,\mathrm{day}^{-1}$, corresponding to an elimination half-life of approximately $10.4$ hours and a characteristic residence time of around $15$ hours. For an order-of-magnitude cross-validation, Shirure et al. \citep{shirure2018tumor} documented tumor interstitial fluid residence times spanning $2.2$ to $11$ hours within microfluidic vascularized tumor models. Although physical fluid perfusion does not directly govern biochemical substrate decay, both phenomena operate within an equivalent hourly regime, substantiating $\gamma_R=1.6\,\mathrm{day}^{-1}$ as a grounded estimate. Active cellular uptake is decoupled and accounted for via $\gamma_C$ and $\gamma_T$, where $\gamma_C > \gamma_T$ captures the dominant metabolic consumption of the neoplastic compartment.
	
\subsubsection{Asymmetric metabolic consumption}
\label{sec:2.4.2}

A defining hallmark of tumor-induced immunosuppression is the aggressive depletion of nutrients in the microenvironment. Tumor cells extensively upregulate glucose transporters (e.g., GLUT1) to fuel their unconstrained mitosis. To quantify this metabolic sink, we assume that a solid tumor reaching its macro-carrying capacity ($C_M = 8.74\times 10^8$ cells) exerts a total consumption pressure comparable to or slightly exceeding the microenvironmental clearance rate, i.e., $\gamma_C C_M = O(\gamma_R)$. By setting $\gamma_C C_M \approx 4 \gamma_R$, we determine the cell-specific tumor consumption rate as $\gamma_C \approx 7.3 \times 10^{-9}\,\mathrm{cell}^{-1}\mathrm{day}^{-1}$.
	
Although activated effector T cells possess substantial metabolic demands, neoplastic tissue overwhelmingly dominates overall substrate capture due to its macroscopic biomass and hypermetabolic state. In classical \textit{in vivo} perfusions, Warburg and colleagues observed that blood traversing tumor tissue exhibited an arteriovenous glucose depletion of roughly $70\,\mathrm{mg}$ per $100\,\mathrm{mL}$, compared with only $2$ to $18\,\mathrm{mg}$ in resting normal tissues \citep{Warburg}. While whole-tissue measurements reflect hemodynamics rather than individual cellular clearance rates, recent studies confirm that extensive glucose consumption by tumor cells depletes interstitial nutrients, thereby impairing T cell glycolysis and effector function \citep{pmid:26321679}. These observations justify assigning a higher consumption coefficient to tumor cells. Accordingly, we set $\gamma_T = 7.3\times10^{-10}\,\mathrm{cell}^{-1}\mathrm{day}^{-1}$ and $\gamma_C=7.3\times10^{-9}\,\mathrm{cell}^{-1}\mathrm{day}^{-1}$, yielding $\gamma_C = 10 \times \gamma_T$. This choice captures the competitive metabolic advantage of the tumor while keeping the model formulation mathematically tractable.
	
\subsubsection{Nutritional sensitivity and ultrasensitivity constants} 
\label{sec:2.4.3}	

In the absence of direct dose-response calibrations, the maximal fold-enhancement factors are treated as phenomenological parameters. CD28 costimulation is known to increase T cell glycolytic flux by over $5$-fold \citep{frauwirth2002cd28}, whereas exogenous IL-7 enhances T cell proliferation by approximately $6$- to $12$-fold \citep{geiselhart2001il7}. Although these signaling assays do not treat nutrient concentrations as an isolated independent variable, they provide a realistic range for the capacity of inducible lymphocyte proliferation \citep{buckCellMetabolismDrives2015}. We therefore set the maximum fold-enhancement for T cell proliferation to $\lambda_R=10$.
	
In contrast, tumor cells maintain high baseline metabolic flux driven by constitutive oncogenic signaling and elevated transporter expression \citep{Pavlova2016,VanderHeiden2009,muecklerSLC2GLUTFamily2013}, which suggests a smaller marginal increase in growth rate when nutrient levels rise. In addition, CTL-mediated cytotoxicity involves multiple biophysical steps, including lytic granule biogenesis, exocytosis, and target-cell conjugation, making cell killing less directly sensitive to instantaneous nutrient variations than mitotic expansion \citep{macintyre2014glucose}. We therefore choose $\alpha_R=\eta_R=8$. The resulting hierarchy $\lambda_R>\alpha_R=\eta_R$ represents the assumption that elevated nutrient availability preferentially benefits immune expansion over tumor growth. These values serve as baseline estimates whose influence is systematically evaluated through sensitivity analysis.
	
The Hill coefficients are likewise treated as phenomenological exponents due to the lack of direct binding data. We set $n_1=n_2=2$ to account for moderate sigmoidal transitions in tumor proliferation and cytotoxic efficiency. Both allosteric transport kinetics and the cooperative multi-hit dynamics of CTL clearance support sigmoidal responses, even if they do not uniquely specify integer exponents \citep{hebert1992glut1,ojelabi2018flavonoids,gadhamsetty2017sigmoid,jenski1989kinetic}. For T cell proliferation, we prescribe a steeper response ($n_3 = 4$) to reflect the switch-like activation and multi-signal integration mediated by the mTORC1 pathway \citep{do2020nutrient,saxtonMTORSignalingGrowth2017,long2021crispr,Le2026}. To validate this glucose-dependent proliferation term, we compared our model's prediction with published \textit{in vitro} CFSE dilution data across graded glucose concentrations ($0$--$5$~mM) \citep{jacobs2008glucose}. Because CFSE dilution reports the cumulative fraction of divided cells, we treated it as a relative readout of the proliferation rate, relying on the classical cell-cycle relationship in which the proliferating fraction increases monotonically with the cell production rate \citep{burns1970existence}. With the Hill exponent $n_3=4$, fitting only the mM-scale half-saturation constant accurately reproduced the experimental measurements across both strong ($5\,\mathrm{g/mL}$ anti-CD28; $K_R = 0.35$~mM, $R^2  = 0.85$) and weak ($1\, \mathrm{g/mL}$ anti-CD28; $K_R = 0.11$~mM, $R^2 = 0.98$) costimulation conditions (Appendix~\ref{sec:appendix_validation}, Fig.~\ref{fig:S_tcell_validation}). The relation $n_3>n_1=n_2$ thus reflects the biologically validated feature of heightened immune metabolic sensitivity, and the robustness of our dynamic conclusions to these exponents is examined in the sensitivity analyses.
	
\section{Results}
\label{Sec:3}
	
\subsection{Model Calibration and Global Parameter Sensitivity}
\label{Sec:3.1}
	
To establish biologically plausible baseline parameter values, we calibrated the model using longitudinal \textit{in vivo} measurements from a murine breast cancer model \citep{liuCombinationImmunotherapyMUC12018} (Table~\ref{tab:pars}). Since the model tracks absolute tumor cell numbers whereas the experimental data report macroscopic tumor volumes, we converted cell numbers to tumor volumes using $V = \frac{V_{\text{cell}} C}{V_{\text{fraction}}}$ \citep{Li.NPJSystBiolAppl.2025}. Here, $V_{\text{cell}} = 2.572 \times 10^{-6} \, \text{mm}^3$ denotes the estimated functional volume of a single malignant cell, and $V_{\text{fraction}} = 0.37$ represents the physiological volumetric fraction of the solid intracellular space within the macroscopic tumor mass.
	
\begin{figure*}[pos=htbp]
\centering
\includegraphics[width=0.9\linewidth]{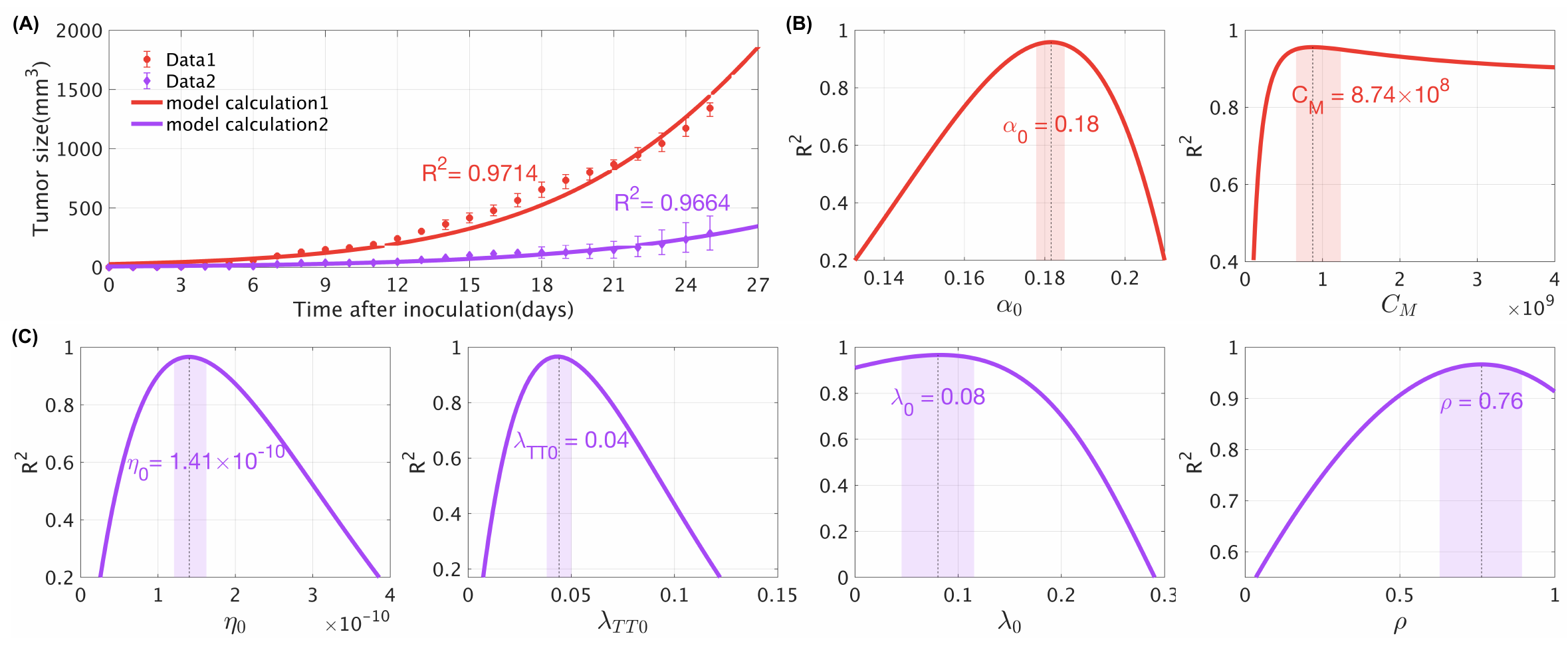}
\caption{\textbf{Data-driven parameter calibration.} (A) Superimposed trajectories of experimental observations and numerical simulations. Data 1 represents the PBS control group; Data 2 denotes the anti-CTLA-4 treatment cohort. (B) Landscape of optimally fitted parameter values for the PBS group. (C) Optimally fitted parameter values for the anti-CTLA-4 group, with shaded regions indicating high-confidence intervals ($R^2 > 0.95$).}
\label{fig:parfit}
\end{figure*}

Fitting all parameters simultaneously to a single pair of trajectories risks parameter non-identifiability. To rigorously circumvent this difficulty, we adopted a stepwise parameter fitting strategy. Initially, by decoupling the T cell-mediated cytotoxicity term theoretically, we used the tumor growth trajectory in the phosphate-buffered saline (PBS) control group to uniquely isolate and fit the intrinsic tumor proliferation parameters. Subsequently, locking in these baseline malignant parameters, we incorporated longitudinal data from the anti-CTLA-4 immunotherapy cohort to identify immune-response kinetics. The goodness of fit was evaluated using the coefficient of determination ($R^2$). As shown in Fig.~\ref{fig:parfit}A, the fitted trajectories agree well with the experimental observations, with $R^2 = 0.9714$ for the PBS group and $R^2 = 0.9664$ for the anti-CTLA-4 group. Figures~\ref{fig:parfit}B and C show the corresponding parameter fit landscapes, where the shaded regions represent parameter combinations satisfying $R^2 > 0.95$. These results show that the calibrated model reproduces the observed tumor trajectories in both experimental groups.
	
\begin{figure*}[pos=htbp]
\centering
\includegraphics[width=0.8\linewidth]{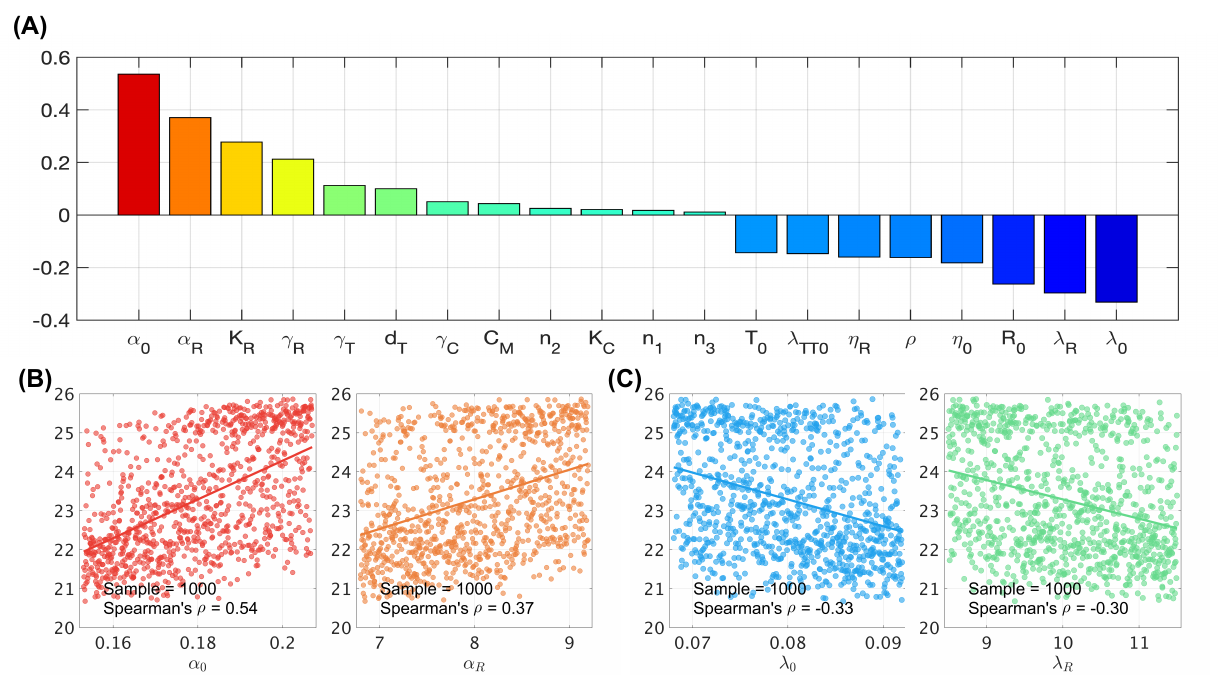}
\caption{\textbf{Global sensitivity analysis of model parameters.} (A) Spearman rank correlation coefficients between model parameters and the final tumor burden. (B) Scatter plots with linear regression fits showing the key parameters ($\alpha_0$, $\alpha_R$) positively correlated with tumor progression. (C) Scatter plots highlighting the key parameters ($\lambda_0$, $\lambda_R$) negatively correlated with tumor burden.}
\label{fig:sensitivity-analysis}
\end{figure*}

With the underlying dynamics fundamentally grounded in experimental data, we conducted a stochastic global sensitivity analysis to untangle the regulatory dominance of nutritional factors on tumor progression. This approach quantifies the macroscopic systemic response to microscopic parametric perturbations. We uniformly sampled the parameter space within a $\pm 15\%$ envelope surrounding the baseline values, generating 1000 distinct parameter cohorts. For each sampled set, a 30-day numerical simulation was executed. The temporal integral of daily tumor cell counts (conceptually analogous to the clinical area under the curve, AUC, for tumor burden) was utilized as the prognostic metric. We then calculated the Spearman rank correlation coefficients to characterize parameter sensitivity (Fig.~\ref{fig:sensitivity-analysis}A).
	
The global sensitivity analysis reveals that the outcome of tumor-immune interaction is predominantly driven by key metabolic and proliferation parameters. The maximum tumor proliferation rate ($\alpha_0$) and the nutrient-dependent enhancement factor for tumor growth ($\alpha_R$) show the strongest positive correlations with final tumor burden (Fig.~\ref{fig:sensitivity-analysis}B). This indicates that the intrinsic replication rate of tumor cells and their efficiency in utilizing available resources are the primary determinants of sustained tumor expansion. In contrast, the baseline T cell proliferation rate ($\lambda_0$) and its nutrient enhancement factor ($\lambda_R$) display the strongest negative correlations with tumor burden (Fig.~\ref{fig:sensitivity-analysis}C). In addition, the baseline nutrient influx rate ($R_0$) also correlates negatively with final tumor size. These results suggest that selectively promoting T cell proliferation and metabolic adaptation, supported by a sufficient substrate supply, is essential for effective tumor suppression.
	
\subsection{Bifurcation Analysis: Regimes of Tumor Control and Escape}
\label{Sec:3.2}	

\begin{figure*}[pos=htbp]
\centering
\includegraphics[width=0.7\linewidth]{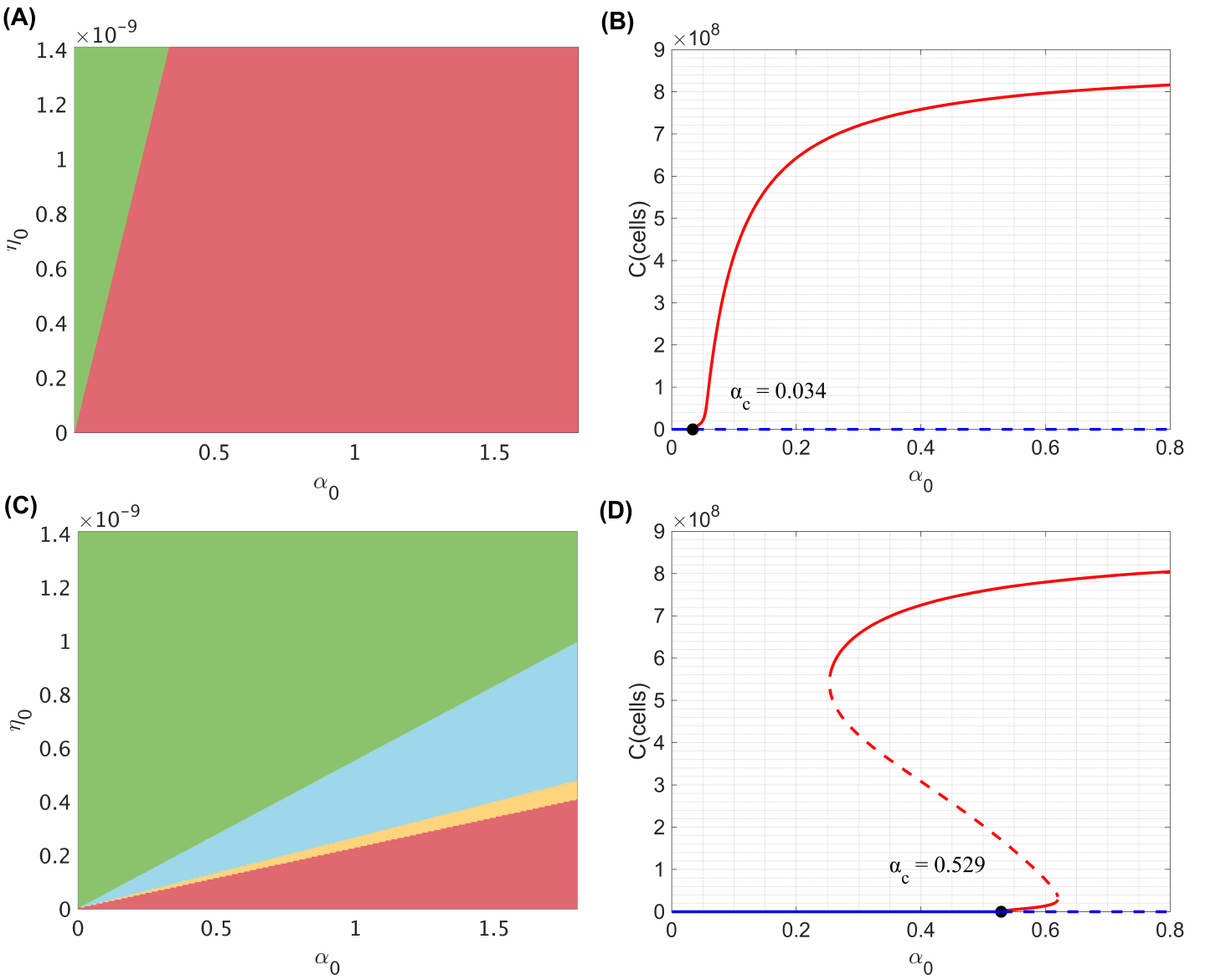}
\caption{\textbf{Nutritional regulation reshapes the parametric stability landscape.}
(A, C) Two-parameter bifurcation mapping in the $(\alpha_0,\eta_0)$ plane for the baseline and nutrition-integrated models. Colors denote the number of steady states: 1 (green), 2 (red), 3 (blue), and 4 (yellow). 
(B, D) Single-parameter bifurcation trajectories of tumor cell counts versus $\alpha_0$. Solid and dashed lines represent stable and unstable equilibria, respectively;  filled black circles denote transcritical bifurcation points.}
\label{fig:bifcompare}
\end{figure*}

To investigate the qualitative dynamics of the coupled tumor-immune-nutrient system, we carry out a numerical bifurcation analysis. This identifies the critical parameter boundaries across which the system undergoes qualitative transitions between tumor eradication, coexistence, and progression. In the two-parameter bifurcation diagrams with respect to $\alpha_0$ and $\eta_0$ (Fig. \ref{fig:bifcompare}A and C), the parameter space is partitioned into four distinct dynamical regimes based on the existence and stability of equilibria. 
	
In the eradication regime (green), the tumor-free equilibrium $E_0$ is the unique stable steady state, ensuring that the immune response clears the tumor regardless of the initial cell numbers. Conversely, in the escape regime (red), trajectories converge to a stable tumor-present equilibrium $E_1$, corresponding to immune failure and persistent tumor expansion. Between these monostable extremes lie regions with multiple attractors: the bistable regime (blue) features the coexistence of stable tumor-free and tumor-present states, where the asymptotic fate of the tumor depends on whether the initial state falls within the corresponding basin of attraction. Finally, the multistable regime (yellow) contains four equilibria, including two distinct stable tumor-present states, indicating that the tumor can stabilize at alternative burden levels depending on initial conditions. 
	
A key observation is that nutritional regulation substantially expands the parameter domain that permits tumor clearance. Comparing the bifurcation structures reveals that the baseline model exhibits strictly monostable regimes separated by a transcritical boundary (Fig.~\ref{fig:bifcompare}A, consistent with Theorem \ref{thm:main_dynamics}), whereas the nutrition-regulated model displays a substantially enlarged clearance region alongside newly emerging bistable and multistable domains (Fig.~\ref{fig:bifcompare}C). Consistent with Theorem~\ref{th:stability}, the tumor-free equilibrium loses stability through a transcritical bifurcation. Specifically, the critical tumor proliferation threshold increases from $\alpha_c=0.034$ in the baseline model (Fig.~\ref{fig:bifcompare}B) to $\alpha_c=0.529$ under nutritional regulation (Fig.~\ref{fig:bifcompare}D), representing an approximately $15.6$-fold increase. Consequently, nutritional regulation maintains the stability of the tumor-free state across a much wider range of tumor growth rates, thereby widening the theoretical window for immune-mediated tumor elimination.
	
\begin{figure*}[pos=htbp]
\centering
\includegraphics[width=0.8\linewidth]{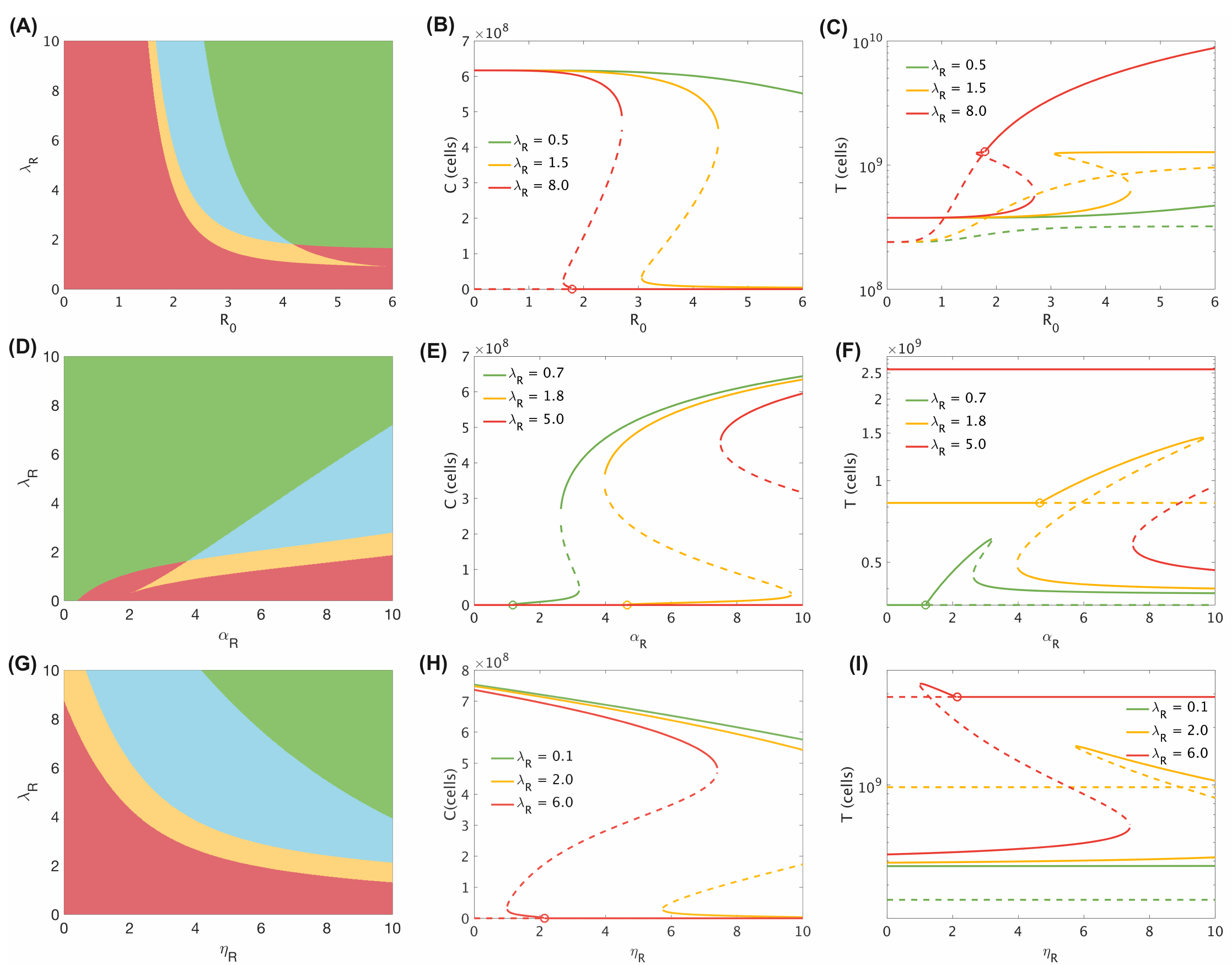}
\caption{\textbf{Stability transitions driven by the nutritional microenvironment.} 
(A, D, G) State distribution in the $(R_0,\lambda_R)$, $(\alpha_R,\lambda_R)$, and $(\eta_R,\lambda_R)$ planes.
(B, E, H) Tumor burden responses and (C, F, I) corresponding T cell dynamics across varying parameter ranges. Solid and dashed lines denote stable and unstable regimes; circles indicate bifurcation points (saddle-node or transcritical).}
\label{fig:bif}
\end{figure*}

To determine how nutritional regulation shapes tumor-immune dynamics, we analyzed the bifurcation responses to nutrient influx ($R_0$), nutrient-dependent tumor proliferation ($\alpha_R$), T cell expansion ($\lambda_R$), and CTL cytotoxicity ($\eta_R$) (Fig.~\ref{fig:bif}). In the $(R_0, \lambda_R)$ parameter plane (Fig.~\ref{fig:bif}A--C), increasing either the nutrient influx or the responsiveness of T cells expands the tumor-free domain. Intermediate parameter combinations produce a bistable regime where the system can settle into either a tumor-persistent state with impaired immunity or a tumor-free state characterized by active immune surveillance. As $\alpha_R$ increases (Fig.~\ref{fig:bif}D--F), the T cell population initially rises because a growing tumor burden provides stronger antigenic stimulation, consistent with the immunosurveillance phase of cancer immunoediting \citep{dunnThreeEsCancer2004}. Beyond a critical threshold, however, excessive tumor proliferation accelerates nutrient depletion and drives the system toward immune escape, resulting in a nonmonotonic T cell response. Elevating $\eta_R$ further expands the tumor-free regime (Fig.~\ref{fig:bif}G--I), confirming that nutrient-mediated enhancement of CTL killing efficiency promotes tumor control. Together, these results demonstrate that treatment outcomes depend not only on total nutrient availability, but fundamentally on whether metabolic resources preferentially fuel T cell expansion and function or cancer proliferation.
	
The identified multistable regimes offer a natural framework for mapping distinct therapeutic modalities onto model parameters and state variables. Immune checkpoint blockade targeting PD-1, PD-L1, or CTLA-4 restores T cell effector function \citep{Topalian2012,Hodi2010}, which corresponds to an increase in the killing parameter $\eta_0$ that shifts the system toward the tumor-free regime (Fig.~\ref{fig:bifcompare}C). Cytokine therapies such as IL-15 and its superagonists enhance $\text{CD8}^+$ T cell proliferation, metabolism, and cytotoxicity \citep{Waldmann2014,Romee2018}, corresponding to increases in $\lambda_R$ and $\eta_R$ (Fig.~\ref{fig:bif}A--C and G--I). In contrast to these parameter perturbations, adoptive cell therapies such as TIL or CAR-T cell therapies directly introduce effector cells into the system \citep{Dudley2002,Maude2014}. Dynamically, this acts as a transient increase in the CTL state variable, capable of pushing the system across the separatrix into the basin of attraction of the tumor-free equilibrium without altering the bifurcation boundaries. Chemotherapy can be viewed as either a decrease in the intrinsic growth rate $\alpha_0$ or an acute reduction in the tumor cell population, both favoring clearance. While these qualitative mappings outline the expected directions of therapeutic action in phase space, quantitative predictions of treatment magnitude will require pharmacodynamic calibration.

\subsection{\textit{In silico} trials: Optimizing infusion protocols in heterogeneous populations}
\label{sec:virtual_cohort}
	
To assess the robustness of nutritional interventions against inter-individual heterogeneity, we conducted \textit{in silico} trials using a virtual cohort of $N=1000$ mice. Six key model parameters were sampled across the virtual population via Latin hypercube sampling, with ranges restricted to the parameter domain satisfying $R^2>0.95$ during model calibration (Section~\ref{Sec:3.1} and Fig.~\ref{fig:parfit}). This setup generates a heterogeneous cohort whose simulated dynamics remain consistent with the calibrated experimental data.
	
We compared nutrient infusion protocols following a 14-day tumor establishment period without exogenous nutrient input ($R_0=0$). Nutritional intervention was initiated on day 15 and sustained for the remainder of the simulation. The protocols differed in three aspects: total dose, daily administration frequency, and temporal delivery profile (Table~\ref{tab:2}). The high-dose protocols delivered three times the cumulative nutrient input of the low-dose protocols. For each dose level, Plans 1, 2, and 3 divided the daily treatment into one, two, or three daily infusion windows, respectively, while the delivery profile was either constant or decreasing.
	
Within each dose level, all protocols were normalized to deliver the same cumulative nutrient input, allowing the effect of temporal delivery to be evaluated independently of total dose. The constant protocols maintained a fixed input rate $R_0$ during the designated two-hour infusion windows. The front-loaded (decreasing) protocols used a time-dependent input $R_0(t)$, with a larger initial rate followed by a gradual reduction. The integral of $R_0(t)$ over the treatment period was constrained to equal that of the corresponding constant protocol. Detailed protocol settings are provided in Table~\ref{tab:2}.
	
\begin{table*}[h!]
\centering
\small
\caption{\textbf{Design matrix and parameterization of the nutritional intervention protocols.} 
Nutrient flux ($R_0$) values for both constant and linearly decreasing modes are listed. The decreasing mode follows a linear decay over the treatment phase ($t>14$), with the daily dose on day 15 exactly 5 times that on day 80, while conserving total nutrient mass identical to the constant mode. The initial 14-day period ($t \le 14$) serves as an unmitigated tumor establishment phase ($R_0 = 0$). Within each dosage tier, all plans (1--3) deliver an identical total nutrient mass.}
\label{tab:2}
\renewcommand{\arraystretch}{1.2}
\begin{tabular}{@{} l >{\raggedright\arraybackslash}p{3.8cm} c c c c c @{}} 
\toprule
\textbf{Protocol} & \textbf{Daily Windows} & \textbf{Frequency} & \multicolumn{2}{c}{\textbf{Constant Flux ($R_0$)}} & \multicolumn{2}{c}{\textbf{Decreasing Flux ($R_0$)$^*$}} \\
\cmidrule(lr){4-5} \cmidrule(lr){6-7} 
& (Each window: 2 h) & & \textbf{Low-Dose} & \textbf{High-Dose} & \textbf{Low-Dose} & \textbf{High-Dose} \\ 
\midrule
\textbf{Plan 1} & 12:00 -- 14:00 & $1$ dose/day & $18$ & $54$ & $30 \to 6$ & $90 \to 18$ \\ \addlinespace
\textbf{Plan 2} & 06:00 -- 08:00, \newline 18:00 -- 20:00 & $2$ doses/day & $9$ & $27$ & $15 \to 3$ & $45 \to 9$ \\ \addlinespace
\textbf{Plan 3} & 06:00 -- 08:00, \newline 12:00 -- 14:00, \newline 18:00 -- 20:00 & $3$ doses/day & $6$ & $18$ & $10 \to 2$ & $30 \to 6$ \\
\bottomrule
\end{tabular}
		
\begin{minipage}{14cm}
$^*$: $30 \to 6$ indicates that $R_0 = 30$ on the first day and $R_0 = 6$ on the last day of treatment. 
\end{minipage}
\end{table*}
	
\begin{figure*}[pos=htbp]
\centering
\includegraphics[width=0.8\linewidth]{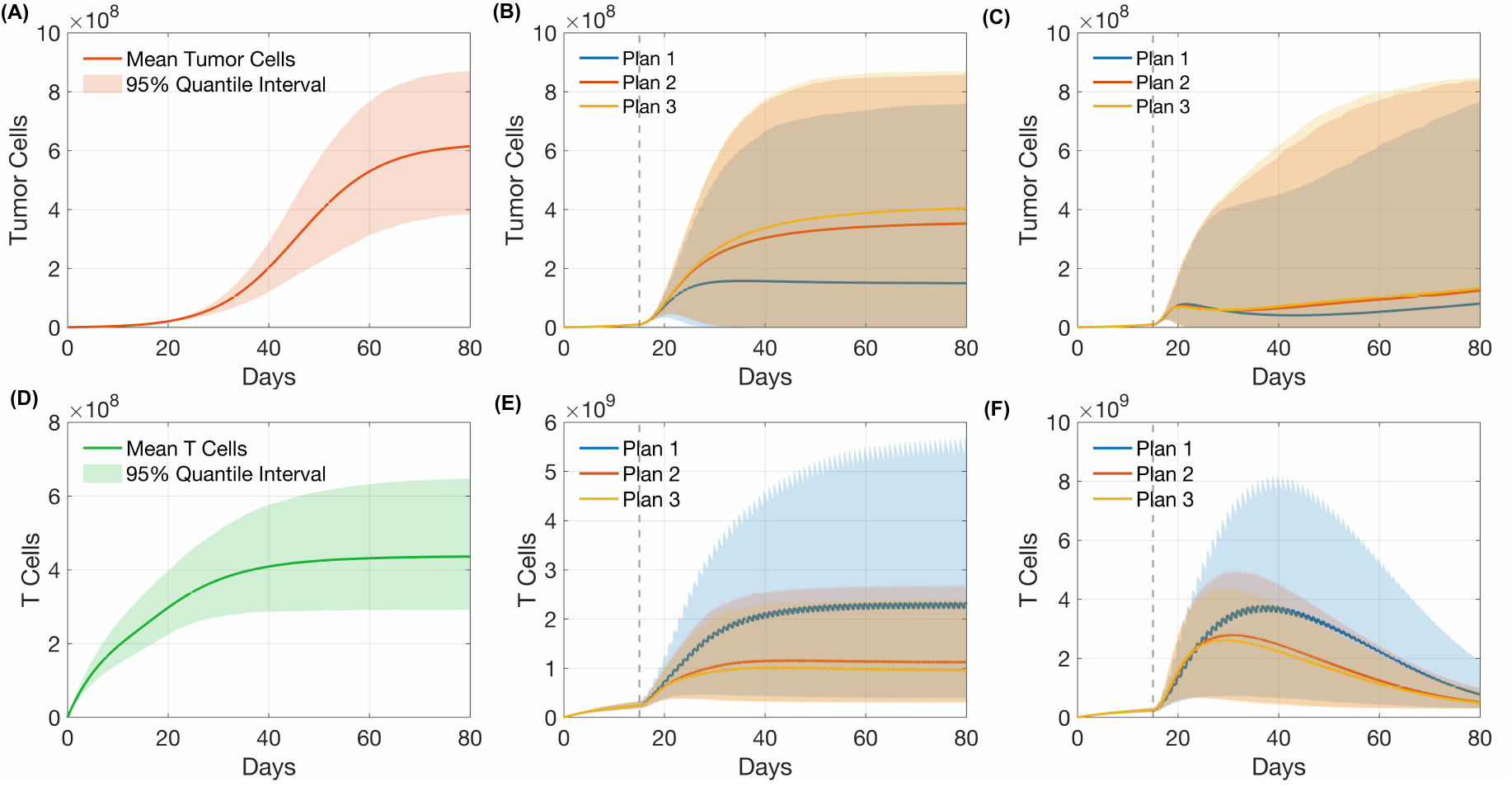}
\caption{\textbf{Virtual cohort dynamics under low-intensity nutritional support.}
(A, D) Baseline trajectories demonstrating uncontrolled tumor escape in the absence of nutritional support. (B, E) Persistent malignancy alongside stabilized T cell populations under a continuous (constant) infusion protocol. 
(C, F) Decreasing infusion leads to an early peak in T cell density, followed by sustained tumor suppression. Dotted lines signify the onset of nutritional therapy.}
\label{fig:mouselow}
\end{figure*}

Representative dynamics for a typical virtual individual under low-dose conditions are illustrated in Fig.~\ref{fig:mouselow}. While all forms of intervention enhanced the T cell pool relative to the control (Fig.~\ref{fig:mouselow}A, D), the temporal profile of nutrition profoundly dictated the tumor's trajectory. Under constant infusion, both tumor and T cell counts exhibited monotonic convergence toward a nutrient-rich steady state (Fig.~\ref{fig:mouselow}B, E). 
	
In contrast, the decreasing infusion strategy (front-loaded dosing) induced superior tumor regression (Fig.~\ref{fig:mouselow}C, F). This performance gain is mechanistically rooted in early T cell kinetics: the high-flux initial phase ignites a rapid T cell expansion, generating a potent effector peak that effectively clears the bulk of the tumor mass. Once the tumor burden is reduced, it remains manageable even as nutritional support tapers off. This finding highlights that dynamic dose-shaping can achieve a critical \textit{fast-response, stable-control} effect that static protocols fail to reach.
	
\begin{figure*}[pos=htbp]
\centering
\includegraphics[width=0.8\linewidth]{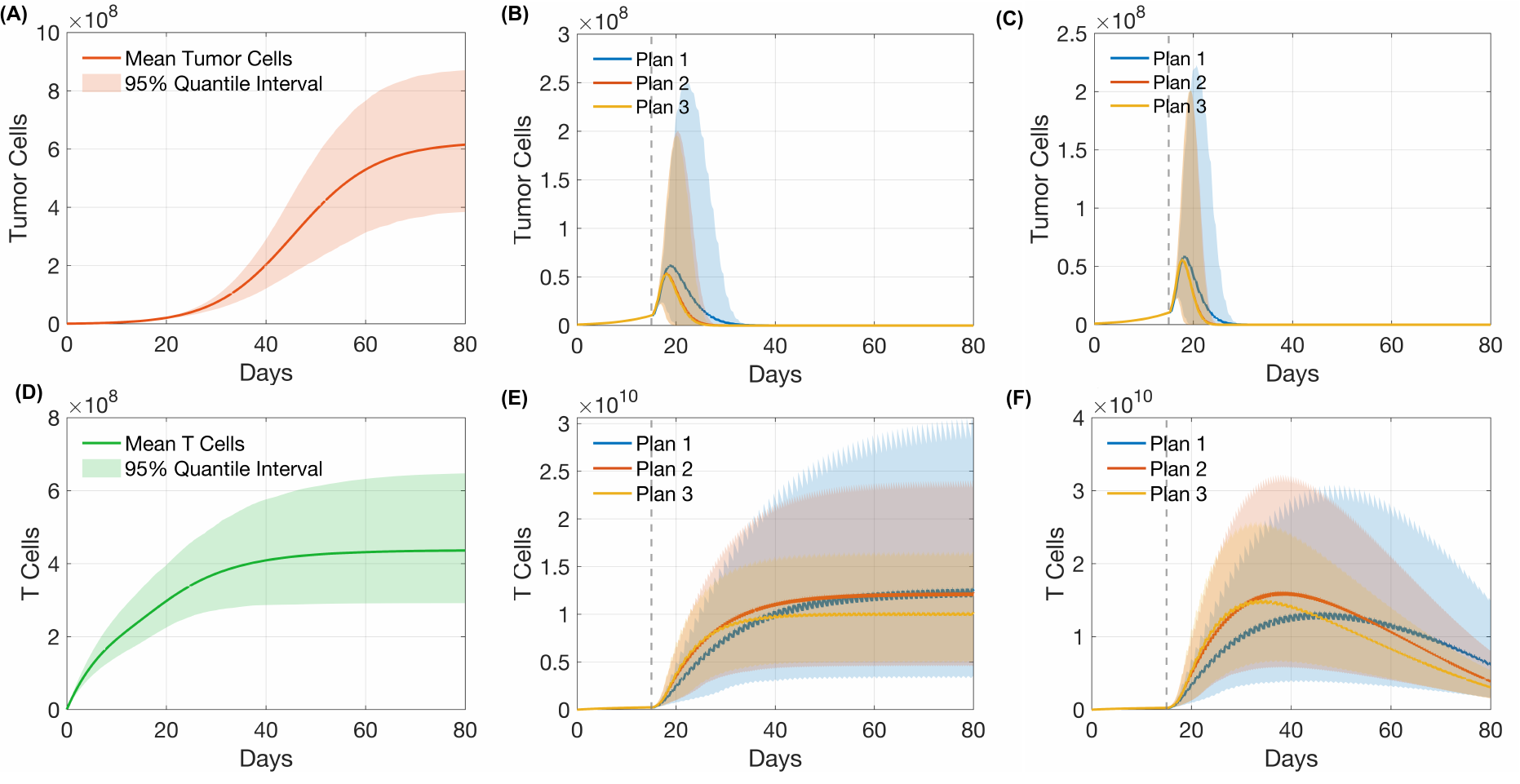}
\caption{\textbf{High-dose nutritional front-loading accelerates complete tumor regression.}
(A, D) No-intervention baseline trajectories.
(B, E) Constant high-dose infusion achieves potent but gradual tumor suppression.
(C, F) The decreasing infusion strategy acts as a metabolic catalyst, inducing a sharper T cell response and driving the tumor burden to near-elimination ($\sim10^2$ cells) obviously faster. Vertical dotted lines indicate treatment onset.}
\label{fig:mousehigh}
\end{figure*}

Escalating the cumulative dose to three times the baseline obviously widened the therapeutic window (Fig.~\ref{fig:mousehigh}). Under high-dose conditions, tumor populations were rapidly suppressed to near-undetectable levels ($\sim10^2$ cells). Notably, while both strategies were effective at high doses, the decreasing strategy achieved faster and more complete volumetric regression (Fig.~\ref{fig:mousehigh}C, F). This suggests that high-dose front-loading acts as a metabolic catalyst for the immune system, pushing its state into the tumor-free equilibrium) basin of attraction more efficiently.
	
\begin{figure*}[pos=htbp]
\centering
\includegraphics[width=0.8\linewidth]{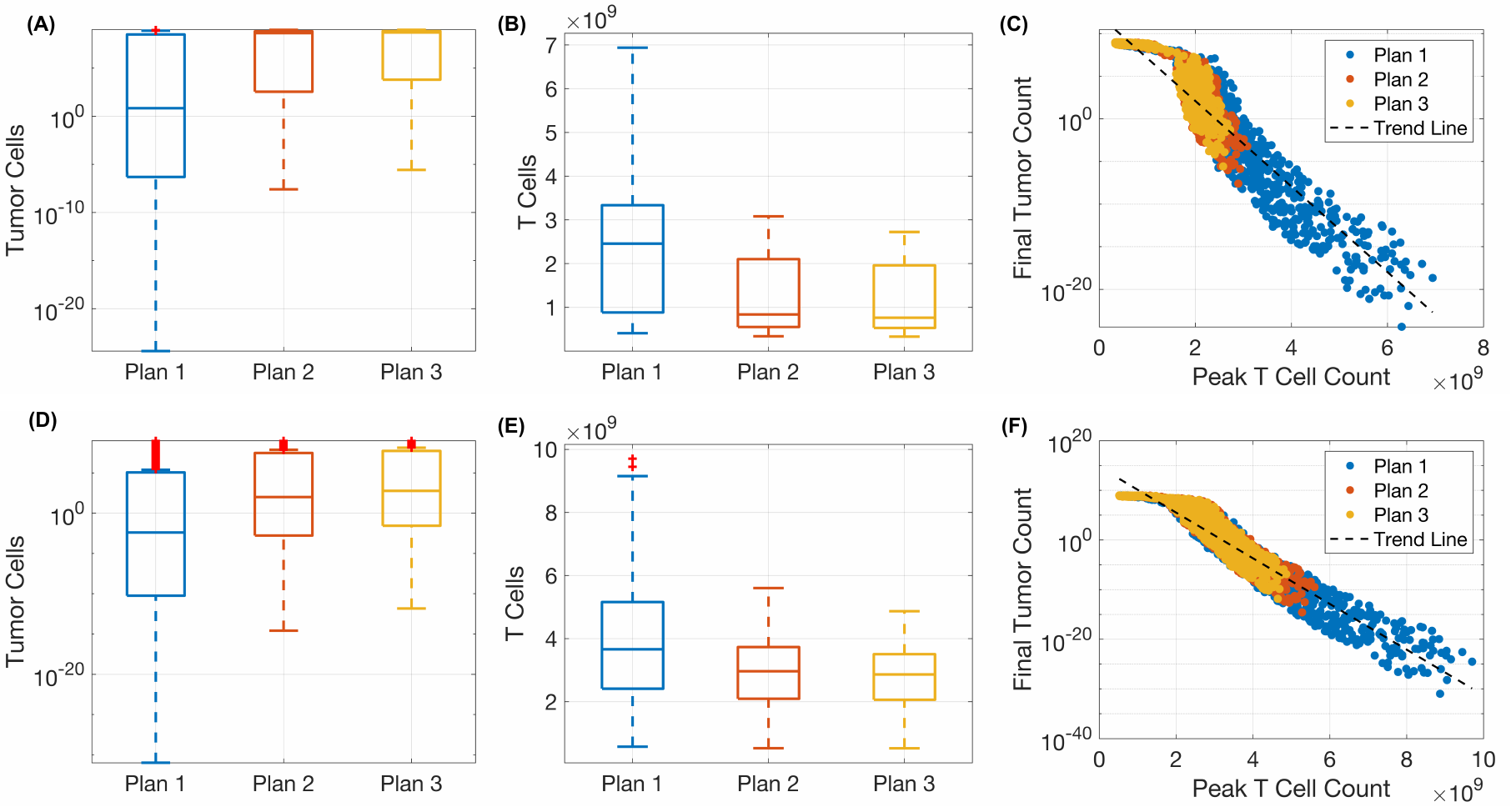}
\caption{\textbf{Mechanistic correlation between early immune activation and long-term therapeutic efficacy.} Global population statistics under low-dose conditions for the constant (A--C) and decreasing (D--F) infusion protocols. (A, D) Box plots comparing final tumor cell counts at day 80. (B, E) Box plots representing the peak effector T cell density. (C, F) Scatter plots revealing a pronounced negative correlation between the initial T cell peak magnitude and the terminal tumor burden, underscoring the prognostic value of early, intense immune activation.}
\label{fig:mousescatter}
\end{figure*}

To quantify the mechanistic nexus between immune activation and therapeutic outcome, we performed a population-wide statistical analysis (Fig.~\ref{fig:mousescatter}). Under low-dose conditions, the decreasing strategy yielded a lower median tumor burden (Fig.~\ref{fig:mousescatter}D) compared to the constant strategy (Fig.~\ref{fig:mousescatter}A), directly corresponding to a higher T cell peak magnitude (Fig.~\ref{fig:mousescatter}E vs. B). Scatter plot analysis revealed a strong negative correlation between the initial T cell peak and the final tumor cell count at day 80 (Fig.~\ref{fig:mousescatter}C, F), providing quantitative evidence that the intensity of the early-phase metabolic-immune response heavily dictates the prognostic fate of the tumor.
	
\begin{figure*}[pos=htbp]
\centering
\includegraphics[width=0.8\linewidth]{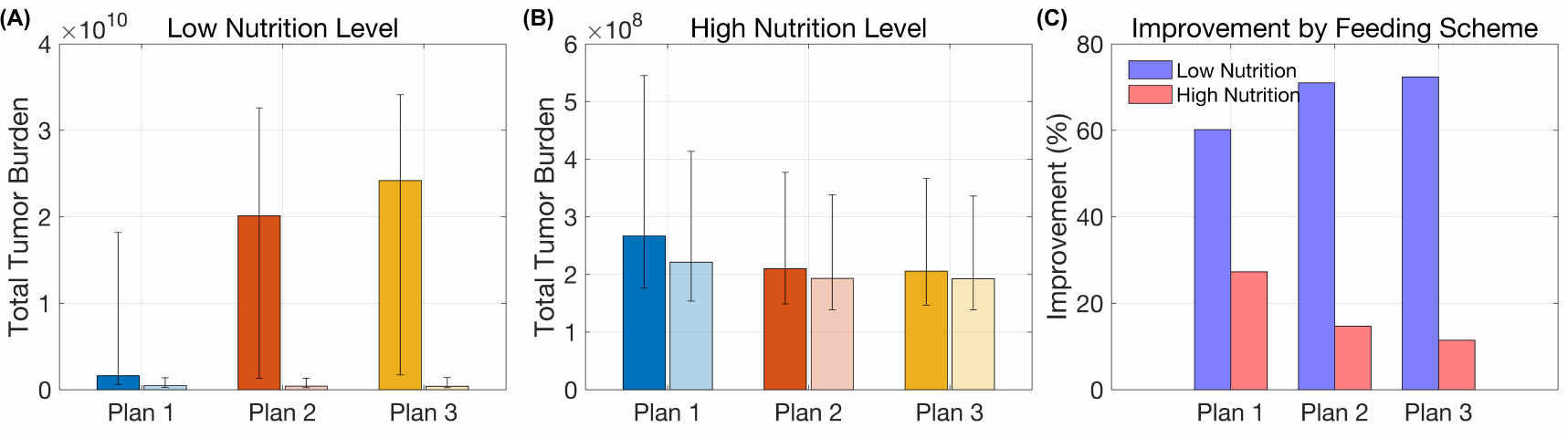}
\caption{\textbf{Comparative meta-analysis of cumulative tumor burden across varied infusion regimens.}
(A, B) Time-integrated tumor cell counts (AUC equivalent) under low and high total nutrient thresholds, respectively. Central markers and corresponding error bars denote the median and interquartile range (IQR). Solid bars correspond to the constant infusion baseline; translucent bars represent the decreasing strategy.
(C) The relative efficacy improvement rate of the decreasing strategy over its constant counterpart, highlighting maximal clinical benefit when applied via high-frequency daily regimens (Plans 2 and 3).}
\label{fig:mousecompare}
\end{figure*}

Finally, we evaluated the cumulative tumor burden (AUC) as an integrated metric of efficacy across all protocols (Fig.~\ref{fig:mousecompare}). Across both dosage levels and all administration frequencies, the decreasing strategy (translucent bars) consistently outperformed the constant strategy (solid bars). Remarkably, the decreasing strategy also reduced inter-individual variance (narrower interquartile ranges), suggesting higher \textit{predictive robustness} across heterogeneous populations. The calculated improvement rate (Fig.~\ref{fig:mousecompare}C) further validates that a multifaceted approach, such as multi-dose, front-loaded infusion, maximizes the immune system's metabolic advantage over malignant cells.
	
In conclusion, the virtual trials predict that a larger initial nutrient input followed by gradual tapering provides more consistent tumor control than constant infusion at the same cumulative dose. This advantage may arise from differences in the temporal responses of T cells and tumor cells to nutrient availability. Early metabolic signals regulate T cell activation, proliferative commitment, and exhaustion through pathways involving c-Myc and mTORC1 \citep{Le2026,Sharma2025}. At the same time, transient nutrient restriction followed by renewed availability can enhance CD8$^+$ T cell function and tumor clearance \citep{KleinGeltink2020}. Activated effector T cells require GLUT1-mediated glucose uptake for the early glycolytic switch driving rapid growth and clonal expansion \citep{macintyre2014glucose}. In contrast, tumor cells depend more on sustained nutrient availability to support continuous proliferation and to engage compensatory programs under nutrient stress, such as autophagy and enhanced nutrient scavenging \citep{Pavlova2016}, consistent with the divergent responses of cancer and immune cells to nutrient restriction \citep{Lyssiotis2017}. The decreasing protocol may therefore provide an early nutrient window for T cell expansion while limiting prolonged nutritional support for tumor growth. This interpretation is consistent with evidence that nutrient restriction can enhance effector T cell function and improve immunotherapy response \citep{Oswald2025}, and that early nutrient exposure can induce persistent metabolic changes in T cells \citep{Kumar2024}. Because $R$ models glucose as the primary rate-limiting substrate, these results support a hypothesis regarding the timing of glucose delivery rather than a specific dietary or clinical regimen. Experimental validation is required to determine the optimal concentrations, doses, and delivery schedules.
	
\section{Discussion}
\label{Sec:4}

In this study, we formulated an ODE framework to quantitatively investigate how dynamic nutritional regulation governs tumor-immune interactions, and used it to examine how substrate delivery can be scheduled alongside immunotherapy. The model explicitly accounts for the metabolic competition between tumor cells and CTLs for shared resources and reproduces published \textit{in vivo} tumor growth curves closely under both control and anti-CTLA-4 treatment ($R^2 > 0.96$, Fig.~\ref{fig:parfit}). Combining bifurcation analysis with \textit{in silico} trials, we characterized the nonlinear dynamical regimes that arise from metabolic constraints.
	
Global sensitivity analysis identified the key kinetic bottlenecks governing tumor burden. Our results demonstrate that increasing the nutrient-dependent enhancement of T cell proliferation ($\lambda_R$) and ensuring adequate baseline nutrient influx ($R_0$) are the primary factors promoting tumor suppression. In contrast, stronger nutrient-driven enhancement of tumor growth ($\alpha_R$) drives tumor escape. These parametric insights mathematically capture the metabolic competition within the TME, where limited glucose availability reduces the nutrient-driven enhancement of T cell proliferation and cytotoxicity \citep{ghesquiereMetabolismStromalImmune2014}. Our model formalizes this qualitative observation into a set of explicit, testable dynamical relationships.
	
Bifurcation analysis further clarified how nutritional coupling reshapes the phase portrait and the partitioning of parameter space. While the baseline model without nutritional coupling is strictly monostable, incorporating nutrient dynamics generates regions of bistability and multistability. The coexistence of two attracting basins may be relevant clinically. Under identical parameter values, whether the system evolves toward tumor clearance or persistent growth depends on whether the initial tumor and immune populations lie in the basin of attraction of clearance or of persistence. This dependence on initial conditions offers a dynamical explanation for why individuals with comparable baseline characteristics often exhibit divergent responses to the same treatment \citep{hegdeTop10Challenges2020}. Moreover, nutritional support shifts the critical bifurcation thresholds, widening the parameter region for immune-mediated tumor clearance. 
	
To explore the therapeutic implications of these dynamical features, we evaluated alternative delivery protocols across a heterogeneous virtual cohort of $N = 1000$ mice. These \textit{in silico} trials showed that a dynamic, front-loaded infusion regimen (high initial delivery followed by gradual tapering) consistently outperformed constant-infusion protocols at a matched cumulative dose. This front-loaded schedule acts as an early metabolic boost that accelerates initial T cell expansion; this remains a model-derived hypothesis that warrants direct experimental testing. The resulting surge in effector cells reduces the tumor burden before tumor cells can exploit the surplus resources. This prediction questions the implicit assumption that evenly distributed or continuous metabolic support is optimal, and suggests that time-varying delivery profiles may better match the transient kinetics of T cell activation. In our cohort simulations, the front-loaded strategy not only reduced the median tumor burden across the population, but also narrowed the inter-individual variability, consistent with more predictable control despite underlying parameter heterogeneity. Because the protocols differ only in how glucose supply is distributed over time, this prediction concerns the timing of glucose delivery rather than overall nutritional status, and would be most directly testable in regimens where substrate input can be controlled, such as parenteral nutrition or peri-treatment fluid management.
	
Despite these dynamical insights, our model has several limitations. First, the ODE formulation assumes a spatially well-mixed environment and does not account for spatial heterogeneity, such as hypoxic or necrotic cores and localized glucose gradients. Future work could employ partial differential equations or hybrid agent-based models to capture the spatiotemporal organization of tumor, immune, and nutrient interactions \citep{nortonMultiscaleAgentbasedHybrid2019, ghaffarizadehPhysiCellOpenSource2018}. Second, $R$ tracks glucose alone, as the rate-limiting substrate in the TME. This simplification makes it possible to analyze glucose-dependent delivery schedules, but it cannot resolve the distinct roles of other metabolically relevant substrates, such as glutamine and other amino acids, as well as fatty acids \citep{faubertMetabolicReprogrammingCancer2020, sinclairControlAminoacidTransport2013}. This choice was dictated by the available calibration data (Section~\ref{Sec:2.4}), which provide temporal tumor growth curves but not paired, time-resolved measurements of substrate concentrations. Under this constraint, adding substrate-specific variables would leave the corresponding enhancement parameters unidentifiable. Parameterizing and validating such multi-substrate models will therefore require paired time courses of tumor growth and metabolite concentrations. Third, the immune compartment in our model is limited to cytotoxic effector T cells, omitting regulatory T cells (Tregs), tumor-associated macrophages (TAMs), and myeloid-derived suppressor cells (MDSCs) \citep{engblomRoleMyeloidCells2016}. Including these immunosuppressive populations will be an important step toward capturing broader regulatory feedback within the microenvironment.
	
In conclusion, this study integrates nonlinear dynamical analysis with population-level computational trials to examine how metabolic availability shapes tumor-immune outcomes. In the calibrated model, simulations predict that front-loaded, time-varying glucose delivery can improve anti-tumor immunity relative to constant infusion at the same cumulative dose. These results offer a quantitative framework for evaluating time-dependent metabolic support during immunotherapy, and indicate that the temporal structure of nutritional delivery, not only its total amount, can be treated as a design variable.
	
\appendix
	
\refstepcounter{section}%
\section*{Appendix A. Proofs for the 2-dimensional tumor-immune ODE model}
\label{app:2dproofs}
	
\begin{proof}[\textbf{Proof of Proposition~\ref{prop:invariant_set}}]
To prove the positivity, we show that the vector field on the boundaries implies invariance. On the axis $x = 0$, $\dot{x} = 0$; on $y = 0$, $\dot{y} = d_T g(x) > d_T \rho > 0$. By the uniqueness of solutions to Lipschitz continuous systems, trajectories starting in the positive quadrant cannot cross the axes.
		
To prove the boundedness, we examine the vector field on the outer boundaries of $\Omega$. On the line $x = 1$, we have $\dot{x} = -\beta y < 0$ for $y > 0$. Thus, the tumor population cannot exceed its carrying capacity. On the line $y = \frac{1}{1 - \mu}$, since $g(x) < 1$ for all $x$, we have
$$\dot{y} = d_T \left((\mu y + 1) g(x) - y\right) < d_T \left(\mu y + 1 - y \right) = d_T (1 - (1-\mu) y).$$
Substituting $y = \frac{1}{1 - \mu}$, we get $\dot{y} < d_T (1 - 1) = 0$.
		
Therefore, the vector field points strictly inward along the upper boundaries of $\Omega$. Any trajectory starting outside will asymptotically enter $\Omega$, and limiting sets are contained within $\Omega$.
\end{proof}
	
\begin{proof}[\textbf{Proof of Theorem~\ref{thm:dulac}}]
We employ the Bendixson-Dulac criterion. Consider the Dulac function $B(x, y) = \frac{1}{x}$ for $x > 0$. The divergence of the vector field $\mathbf{f} = (P, Q)^T$ scaled by $B$ is given by:
$$
D(x, y) = \nabla \cdot (B \mathbf{f}) = \frac{\partial (BP)}{\partial x} + \frac{\partial (BQ)}{\partial y},
$$
where
\begin{eqnarray*}
P&=& \alpha x (1 - x) - \beta x y,\\
Q &=& d_T ((\mu y + 1) g(x) - y).
\end{eqnarray*}
Computing the partial derivatives, we obtain
$$\dfrac{\partial (BP)}{\partial x} = - \alpha,\quad   \dfrac{\partial (BQ)}{\partial y} = \frac{d_T}{x} \left(\mu g(x) - 1 \right).$$
Therefore, the divergence is:
\begin{equation}
D(x, y) = -\alpha + \frac{d_T}{x} (\mu g(x)  -1).
\end{equation}
Since $\mu \in (0, 1)$ and the activation function satisfies $g(x) \le 1$ for all $x \ge 0$, it follows strictly that $\mu g(x) < 1$. Consequently, $\mu g(x) -1 < 0$. Given $\alpha > 0$ and $ x> 0$, we have:
$$D(x, y) < 0, \quad \forall (x, y) \in \mathbb{R}^2_+.$$
Since the divergence is strictly negative throughout the domain, the Bendixson-Dulac criterion guarantees the non-existence of closed orbits.
\end{proof}
	
\begin{proof}[\textbf{Proof of Theorem~\ref{thm:main_dynamics}}]
The Jacobian matrix of the system is
$$J(x, y) = \begin{bmatrix}
\alpha (1 - 2 x) - \beta y & - \beta x\\
d_T (\mu y +1) g'(x) & d_T (\mu g(x) -1)
\end{bmatrix}.
$$
		
\textbf{(1) Stability of $E_0$:} At $E_0$, the Jacobian is diagonal: $J(E_0) = \mathrm{diag}(\alpha - \frac{\beta \rho}{1 - \mu \rho}, d_T (\mu \rho - 1))$.The eigenvalues are $\lambda_1 = \alpha - \alpha_c = \alpha_c (R_I - 1)$ and $\lambda_2 = d_T (\mu \rho) < 0$. $E_0$ is stable if and only if $\lambda_1 < 0$, which means $R_I < 1$.
		
\textbf{(2) Stability of $E_1$:} At $E_1 = (x^*, y^*)$, which exists only for $R_I > 1$, we have $y^* = \frac{\alpha}{\beta} (1 - x^*)$. The trace and determinant of $J(E_1)$ are:
$$\operatorname{Tr}(J(E_1)) = -\alpha x^* - \frac{d_T \beta}{\mu \alpha (1 - x^*) +  \beta} < 0,$$
$$\operatorname{Det}(J(E_1)) = \frac{\alpha \beta d_T x^*}{\mu \alpha (1 - x^*) + \beta} + d_T \beta (\mu y^* + 1) g'(x^*) x^* > 0,$$
since $g'(x^*) > 0$ for $x^* > 0$. As $\operatorname{Tr}(J) < 0$ and $\operatorname{Det}(J) > 0$, $E_1$ is locally asymptotically stable whenever it exists.
		
\textbf{(3) Global Stability:} From Proposition \ref{prop:invariant_set}, solutions are bounded in $\Omega$. From Theorem~\ref{thm:dulac}, there are no periodic orbits. By the Poincar\'{e}-Bendixson theorem, all trajectories must converge to an equilibrium.
		
If $R_I < 1$, $E_0$ is the sole, locally stable equilibrium in $\Omega$. Thus, it must be the global attractor.
		
If $R_I > 1$, the only stable equilibrium is $E_1$. The unstable manifold of the saddle $E_0$ lies along the $x$-axis, directing trajectories into the interior of $\Omega$, away from the boundary. As the $y$-axis is the stable manifold of $E_0$ and is invariant, no trajectory can cross from $x> 0$ to $x = 0$. Therefore, all trajectories starting in the interior of $\Omega$ must converge to $E_1$. This rules out homoclinic/heteroclinic cycles and establishes $E_1$ as the global attractor for the positive quadrant.
		
At $R_I = 1$, the eigenvalue $\lambda_1$ crosses zero, confirming a transcritical bifurcation.
\end{proof}
	
\refstepcounter{section}%
\section*{Appendix B. Proofs for the 3-dimensional tumor-immune-nutrient ODE model}
\label{app:3dproofs}
	
\begin{proof}[\textbf{Proof of Theorem~\ref{th:wellposeness_3D}}]
Consider the vector field on the boundary surfaces of the positive orthant $\mathbb{R}^3_+$. Since $\dfrac{dx}{dt}\big|_{x=0} = 0$, the $yz$-plane is invariant. Thus, $x(t) \ge 0$. On the $xz$-plane ($y = 0$), we have $\frac{dy}{dt} = d_T g(x) \geq d_T \rho > 0$. On the  $xy$-plane ($ z = 0$), we have $\frac{dz}{d t} = \sigma > 0$. By the uniqueness of solutions to ordinary differential equations continuously differentiable with respect to their variables, any trajectory initiating in the strictly positive orthant remains strictly positive for all $t > 0$. 
		
Define the theoretical upper bounds for the nutrient-dependent parameters as $\alpha_{\mathrm{max}} = \alpha_0 (1 + \alpha_R)$ and $\mu_{\mathrm{max}} = \mu_0 (1 + \lambda_R)$. 
		
From the positivity of the variables, the first equation in \eqref{eq:nondim_3D} implies
$$
\frac{d x}{ dt} \leq \alpha_{\mathrm{max}} x (1-x).
$$
By the standard comparison principle, $\limsup_{t \to +\infty} x(t) \leq 1$. 
		
Given that the activation function satisfies $g(x) < 1$ for all bounded $x$, the dynamics of $y$ obey
$$
\frac{dy}{ dt} = d_T ((\mu(z) y + 1) g(x) - y)< d_T (\mu(z) y + 1 - y)  \\
\leq d_T(1 - (1 - \mu_{\mathrm{max}}) y).
$$
Under the assumption $\mu_{\mathrm{max}} < 1$, it follows that $\limsup_{t \to +\infty} y(t) \leq \frac{1}{1 - \mu_{\mathrm{max}}}.$
		
Similarly, for the nutrient pool, utilizing the non-negativity of $x, y$, and $z$,
$$\frac{dz}{dt} = \sigma - z(\gamma_{C1} x + \gamma_{T1} y + \gamma_{R}) \leq \sigma - \gamma_R z.$$
Yielding $\limsup_{t \to +\infty} z(t) \leq \frac{\sigma}{\gamma_R}$.
		
Verifying the boundaries of $\Psi$, one readily sees that the vector field points strictly inwards or is tangent along all faces of the rectangular box $\Psi$. Consequently, the system is dissipative and possesses a bounded absorbing set.
\end{proof}
	
\begin{proof}[\textbf{Proof of Theorem~\ref{th:existence}}]
(i) Substituting $x^* = 0$ into \eqref{eq:steady_state}, the second equation explicitly provides the basal T cell population $y^* = \frac{\rho}{1 - \mu(z^*)\rho}$. Setting this into the nutrient balance equation gives:
$$z^* = \frac{\sigma (1 - \mu(z^*)\rho)}{\gamma_{T1}\rho + \gamma_R(1 - \mu(z^*)\rho)} \triangleq p(z^*).$$
Notice that $p(z)$ is a strictly decreasing function for $z \ge 0$ and $p(0) > 0$. By the Intermediate Value Theorem, the curve $w = p(z)$ intersects the line $w = z$ at exactly one point in the interval $(0, z_{\mathrm{max}})$. Thus, $E_0$ uniquely exists.
		
(ii) For the interior steady state ($x^* \neq 0$), the first two equations of \eqref{eq:steady_state} enforce the stoichiometric relations $y^* = \nu(z^*) (1 - x^*)$, and consequently,
\begin{equation}
x^* = \frac{\frac{\sigma}{z^*} - \gamma_{T1} \nu(z^*) - \gamma_R}{\gamma_{C1} - \gamma_{T1} \nu(z^*)} = h(z^*).
\end{equation}
Inserting these geometric constraints back into the immune activation equation $g(x^*) = \frac{y^*}{\mu(z^*) y^* + 1}$ directly yields the threshold identity $g(h(z^*)) = f(h(z^*), z^*)$. A solution to this composition function, provided $x^*$ falls biologically within $(0, 1)$, guarantees the existence of $E_1$.
\end{proof}
	
\begin{proof}[\textbf{Proof of Theorem~\ref{th:stability}}]
(i) At $E_0 = (0, y^*, z^*)$, we have $g(0) = \rho$ and $g'(0) = 0$. The Jacobian matrix evaluates to a block upper-triangular form 
$$
J(E_0) = \begin{bmatrix}
\alpha(z^*) - \beta(z^*) y^* & 0 & 0\\
0 & d_T (\mu(z^*) \rho - 1) & d_T \mu'(z^*) y^* \rho \\
-\gamma_{C1} z^* & -\gamma_{T1} z^* & - \gamma_{T1} y^* - \gamma_R
\end{bmatrix}.
$$
The tumor-directional eigenvalue $\lambda_1 = \alpha(z^*) - \beta(z^*) y^*$ completely decouples from the immune-metabolic subspace. The remaining eigenvalues $(\lambda_2, \lambda_3)$ are determined by the trace and determinant of the lower $2\times 2$ submatrix $M$:
$$\mathrm{Tr}(M) = d_T (\mu(z^*) \rho - 1) - (\gamma_{T1} y^* + \gamma_R) < 0,$$
$$\det(M) = d_T (1 - \mu(z^*) \rho) ( \gamma_{T1} y^* + \gamma_R) + \gamma_{T1} z^* d_T \mu'(z^*) y^* \rho > 0,$$
where we extensively utilized $\mu_{\mathrm{max}} < 1$ and $\mu'(z^*) > 0$. Since $\mathrm{Tr}(M) < 0$ and $\det(M) > 0$, $\lambda_2$ and $\lambda_3$ unequivocally possess negative real parts.
		
Therefore, $E_0$ is a stable node if and only if $\lambda_1 < 0$, which algebraically rearranges to the functional threshold inequality \eqref{eq:RI_z}.
		
(ii) At the tumor-present state $E_1$, the fully coupled Jacobian inherently prevents explicit algebraic factorizations. The Routh-Hurwitz stability conditions computationally guarantee local attraction provided no eigenvalues cross the imaginary axis.
\end{proof}

\section{Validation of the glucose-dependent T cell proliferation term}
\label{sec:appendix_validation}

To empirically justify the Michaelis--Menten (Hill-type) functional form used to describe glucose-dependent T cell proliferation in Section~\ref{Sec:2.3}, we calibrated the saturating response against \textit{in vitro} experimental data from \citet{jacobs2008glucose}. In their experiments, murine T cells were stimulated across a gradient of extracellular glucose concentrations ($R \in [0, 2.0]\ \text{mM}$) under strong ($5\ \mu\text{g/mL}$ anti-CD3 plus $5\ \mu\text{g/mL}$ anti-CD28) or weak ($5\ \mu\text{g/mL}$ anti-CD3 plus $1\ \mu\text{g/mL}$ anti-CD28) costimulation. To directly match the dimensionless saturation factor in our model, the measured proliferation responses were normalized to the interval $[0, 1]$ and fitted using the Michaelis--Menten function
\begin{equation}
	f_{\text{prolif}}(R) = \frac{R}{K_R + R},
\end{equation}
where $K_R$ denotes the half-saturation constant for glucose. For each costimulation condition, $K_R$ was estimated by nonlinear least-squares regression. As shown in Fig.~\ref{fig:S_tcell_validation}, this functional form captures the observed saturation kinetics well under both strong ($K_R = 0.35\ \text{mM}$, $R^2 = 0.85$) and weak ($K_R = 0.11\ \text{mM}$, $R^2 = 0.98$) costimulation, supporting both the Hill-type formulation and the order of magnitude of $K_R$ adopted in the main text.

\renewcommand{\thefigure}{C\arabic{figure}}
\setcounter{figure}{0}
\refstepcounter{figure}\label{fig:S_tcell_validation}

\begin{center}
	\includegraphics[width=0.75\linewidth]{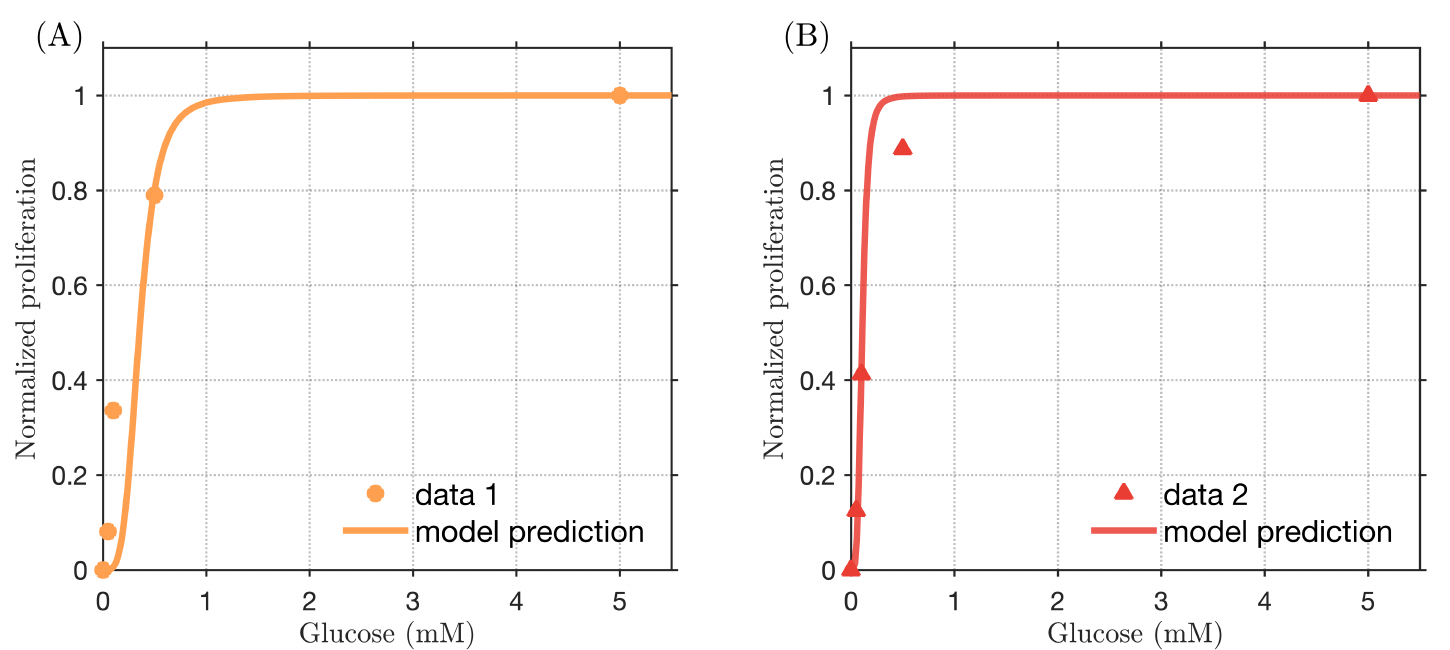}
	
	\vspace{4pt}
	\parbox{0.92\linewidth}{\small 
	\textbf{Figure \thefigure:}\ \ \textbf{Validation of the Hill-type glucose dependence of T cell proliferation.} 
	Normalized experimental proliferation data in $[0, 1]$ (symbols, extracted from \citet{jacobs2008glucose}) and model fits using the saturating function $R/(K_R + R)$ (solid curves) across varying extracellular glucose concentrations under (A) strong CD28 costimulation (5 $\mu$g/mL anti-CD3 + 5 $\mu$g/mL anti-CD28, orange circles; fitted half-saturation constant $K_R = 0.35\ \text{mM}$, $R^2 = 0.85$) and (B) weak CD28 costimulation (5 $\mu$g/mL anti-CD3 + 1 $\mu$g/mL anti-CD28, red triangles; fitted $K_R = 0.11\ \text{mM}$, $R^2 = 0.98$).}
\end{center}

\section*{Acknowledgements}\nonumber
This work is supported by the National Natural Science Foundation of China (NSFC 12331018).
	
\section*{Competing interests}\nonumber
	
The authors declare no competing interests.

\section*{Declaration of generative AI and AI-assisted technologies in the manuscript preparation process}\nonumber
During the preparation of this work, the authors used Google Gemini to improve the readability, grammar, and language flow of the manuscript. After using this tool, the authors reviewed and edited the content as needed and take full responsibility for the content of the published article.
	
\bibliographystyle{model1-num-names}
\bibliography{references.bib}
	
\end{document}